%% file: main.tex
\documentclass{article}

\input{config/packages}
\input{config/style}
\input{config/cleveref}
\input{config/macros}
\newif\ifrecal
\recalfalse
\latencyinapptrue
\optionatrue

\mlsystitlerunning{Weir: Elastic Serving of Test-Time Search under Quality-Aware SLOs}

\begin{document}

\twocolumn[
\mlsystitle{Weir: Elastic Serving of Test-Time Search\\ under Quality-Aware SLOs}

\begin{mlsysauthorlist}
\mlsysauthor{Sukmin Cho}{kaist}
\mlsysauthor{Seungjae Lim}{kaist}
\mlsysauthor{Sangjin Choi}{kaist}
\mlsysauthor{Hyunsu Ye}{kaist}
\mlsysauthor{Wooseok Gwak}{gatech}
\mlsysauthor{Sumin Lee}{kaist}
\mlsysauthor{Youngjin Kwon}{kaist}
\end{mlsysauthorlist}

\mlsysaffiliation{kaist}{KAIST, Daejeon, Republic of Korea}
\mlsysaffiliation{gatech}{Georgia Institute of Technology, Atlanta, GA, USA}

\mlsyscorrespondingauthor{Youngjin Kwon}{yjkwon@kaist.ac.kr}

\mlsyskeywords{LLM Serving, Test-Time Scaling, Test-Time Search}

\vskip 0.3in

\begin{abstract}
\input{sections/00abstract}

\end{abstract}
]

\printAffiliationsAndNotice{}

\input{sections/01introduction}
\input{sections/02background}
\input{sections/03motivation}
\input{sections/04design}
\input{sections/05implementation}
\input{sections/06evaluation}
\input{sections/07related}
\input{sections/08conclusion}

\bibliography{references}
\bibliographystyle{config/mlsys2025}

\input{sections/10ai_disclosure}

\clearpage
\setcounter{figure}{0}\renewcommand{\thefigure}{A\arabic{figure}}
\setcounter{table}{0}\renewcommand{\thetable}{A\arabic{table}}
\setcounter{equation}{0}\renewcommand{\theequation}{A\arabic{equation}}
\renewcommand{\theHfigure}{appendix.\arabic{figure}}
\renewcommand{\theHtable}{appendix.\arabic{table}}
\renewcommand{\theHequation}{appendix.\arabic{equation}}
\input{sections/09appendix}

\input{sections/09appendix_online}

\end{document}

%% file: config/packages.tex
\usepackage{microtype}
\usepackage{graphicx}
\usepackage{subfigure}
\usepackage{booktabs}
\usepackage{multirow}
\usepackage{array}
\usepackage{amsmath}
\usepackage{amssymb}
\usepackage{xcolor}
\usepackage{xspace}
\usepackage{pifont}  
\usepackage{listings}  
\newcommand{\progfn}[1]{\textcolor[HTML]{2A78D6}{\texttt{#1}}}

\usepackage{enumitem}
\usepackage{xurl}      
\usepackage{hyperref}

\graphicspath{{figures/}}

\usepackage{iftex}
\ifXeTeX
  \AtBeginDocument{\usepackage{newtxtext}}
\fi

%% file: config/cleveref.tex
\usepackage{cleveref}

\crefname{figure}{fig.}{figs.}
\Crefname{figure}{Fig.}{Figs.}
\crefname{algorithm}{alg.}{algs.}
\Crefname{algorithm}{Algorithm}{Algorithms}
\crefname{lstlisting}{listing}{listings}
\Crefname{lstlisting}{Listing}{Listings}

\crefformat{section}{\S#2#1#3}
\Crefformat{section}{\S#2#1#3}
\crefmultiformat{section}{\S#2#1#3}{ and \S#2#1#3}{, \S#2#1#3}{, and \S#2#1#3}
\crefformat{subsection}{\S#2#1#3}
\Crefformat{subsection}{\S#2#1#3}
\crefmultiformat{subsection}{\S#2#1#3}{ and \S#2#1#3}{, \S#2#1#3}{, and \S#2#1#3}
\crefformat{subsubsection}{\S#2#1#3}
\Crefformat{subsubsection}{\S#2#1#3}
\crefmultiformat{subsubsection}{\S#2#1#3}{ and \S#2#1#3}{, \S#2#1#3}{, and \S#2#1#3}

%% file: config/macros.tex
\newif\iflatencyinapp
\newif\ifoptiona
\newif\ifcomments
\commentsfalse
\ifcomments
  \newcommand{\todo}[1]{{\color{red}[TODO: #1]}}
  \newcommand{\smcho}[1]{{\color{blue}[smcho: #1]}}
  \newcommand{\claude}[1]{{\color{orange}[claude: #1]}}
\else
  \newcommand{\todo}[1]{}
  \newcommand{\smcho}[1]{}
  \newcommand{\claude}[1]{}
\fi

\newcommand{\sys}{\textsc{Weir}\xspace}

\newcommand{\repo}[1]{\footnote{\href{https://github.com/#1}{\url{github.com/#1}}}}

\DeclareRobustCommand{\circzero}{{\ooalign{\hfil\raisebox{0.15ex}{\scriptsize 0}\hfil\crcr$\bigcirc$}}}

%% file: sections/00abstract.tex

Test-time search improves an LLM’s answers by running many units, each 
generating and judging a candidate step or solution, and aggregating 
completed solutions into a final answer. A larger search budget answers 
correctly more often but takes longer. Under a quality-aware SLO 
requiring correct answers by a deadline, no fixed budget fits every load. 
Larger budgets can improve accuracy at light load but miss deadlines at high load.
Existing systems for test-time search set each search's budget without
regard to the load. We present Weir, a practical serving layer that 
adapts every search's budget as the load changes, without changing 
the search program or the serving engine. As the load rises, Weir 
cuts each search by its program's own ranking of its units, without 
using judge scores as values or offline labeled calibration. It evaluates cuts by fidelity, the overlap between served answer distributions and
those of the program running alone.
A served answer can turn wrong only where it departs from the
program's own; thus the SLO attainment that load can cost is at most the
share of answers that change. Across four
search programs and six policy--judge pairs, Weir attains up to
twice the SLO attainment of existing systems under load and serves programs
they do not support. Under time-varying load, Weir exceeds the best fixed
budget in hindsight by 1.7 points when the rate changes (95\% CI: 0.0 to 3.3).
When the work per request changes, it gains 2.2 points (0.6 to 3.7).

%% file: sections/01introduction.tex
\section{Introduction}
\label{sec:intro}

Test-time scaling improves a model's answers by spending more computation
at inference~\cite{welleck2024decoding,snell2025scaling}, either by
lengthening one chain of reasoning~\cite{guo2025deepseekr1} or by
searching over many candidates~\cite{snell2025scaling,wu2025inference}.
This paper serves the second, \emph{test-time search}. A policy model generates candidate solutions, a judge scores them, and
a search program decides which to extend and which to answer with
(\Cref{fig:programs}). Each policy generation, together with its judge
call if any, is a \emph{unit} of search, one step of a solution in tree search or a whole
solution in Best-of-$N$. At each step, the program ranks the units it
could run, and its \emph{budget} is how many of them it runs. A search
with a larger budget answers correctly more often but takes longer. In
serving, all requests share batched policy and judge
engines~\cite{yu2022orca,kwon2023vllm}. Each unit slows as more
requests arrive~\cite{fu2025dynasor,zhong2026spex}, so the latency
cost of a larger budget grows with the load.

The latency a serving system must meet depends on what its users expect. LLM serving is
usually built for chat, where a user reads tokens as they stream, so it considers
per-token metrics and never checks correctness~\cite{zhong2024distserve,agrawal2024sarathi}. 
In contrast, a user of test-time search sees only the final answer,
expects it to be correct, and accepts a longer wait for it, but not
indefinitely. Serving test-time search thus needs a
\emph{quality-aware SLO}, set per request instead of per token. A request meets it only if its final answer
is correct and arrives by a deadline set by how long the user is
willing to wait. Under this SLO, a wide search achieves the highest accuracy on an idle system, but not
under load. As requests queue, a fixed budget takes longer, and more
searches miss their deadline. The best budget falls as the load rises,
so no fixed budget fits every load. Existing systems for test-time
search~\cite{fu2025dynasor,zhong2026spex,chen2026fasttts} are not
load-aware. They cut latency at light load by stopping early or by
speculating on spare capacity. They still set each search's maximum
budget in advance, regardless of the load, and slow down under load.

A serving system meeting the SLO for test-time search has three goals.
The first is load adaptivity. Since the load changes while requests are in
flight, the system must decide how much of each search to \emph{cut},
meaning which of its units never reach the engine. It must decide this
throughout the search, not only at admission. The second is an SLO-driven search
cut. Among all the units that requests propose, the ones to cut are those whose
loss hurts SLO attainment least across all active searches. The third is 
practicality. Serving should work online without labeled data or
offline calibration, and should support programs through the order in
which they run their units, without changing their search logic. The
last two goals pull against each other. The system must choose cuts
that preserve SLO attainment without relying on correctness labels. Judge scores provide an online signal, 
but remain imperfect proxies for correctness~\cite{gao2023overoptimization,cinquin2025limits}.

We resolve this tension with a label-free objective and one key insight. The server cannot check whether an answer is correct, but it can check whether the answer changed. If cutting a search leaves its answer the same, a correct answer stays correct. The share of answers that stay the same, the \emph{fidelity} of the cut, thus stands in for the accuracy the cut keeps, and \sys cuts so that fidelity stays high. Our key insight is that cutting under this objective does not require measuring actual fidelity. Weighing one request’s unit against another’s seems to require knowing how much each adds to the accuracy, but within one program, comparing units by their order already preserves the most fidelity. No labels or judge scores are needed, so the cut runs online.

\sys puts these ideas into a layer between search programs and the
serving engine. Each step, it values the units that programs propose by
their place in each program's order and compares them against a single
threshold shared by every request. As load grows, the threshold climbs and all searches
shrink together. Admission then passes the surviving units to
the engine in value order and keeps the queue they wait in short. A program integrates through three
API calls without modification. By default, the $k$-th unit in a
program's order gets the value $1/k$, so serving a program needs no
measured curve. Across programs, \sys compares units by value per
unit of engine time. A curve measured from a
program's own answers is optional. It helps where classes of requests
differ in how much each added unit gains.

We evaluate \sys on four search programs and six policy--judge pairs,
including a code model, a reasoning model, and a theorem prover. Under load, \sys
reaches up to twice the SLO attainment of existing systems and serves
Best-of-$N$ with judge selection, which our baselines do not cover. Without being told the load,
it keeps pace with the best static budget at nearly every load. Under
time-varying load, it exceeds the best static budget in hindsight by 1.7
points when the rate changes (95\% CI: 0.0 to 3.3), and by 2.2 points
when the work per request changes (0.6 to 3.7). The work of \sys adds at
most 0.37\% to the critical path of each step.

This paper makes three contributions.
\begin{itemize}[nosep,leftmargin=*,before=\vspace{-.5\parskip}]
  \item \textbf{A quality-aware SLO for test-time search.} We define a
    per-request SLO under which an answer counts only if correct and on
    time, and show that the best search budget then shrinks as load
    increases.
  \item \textbf{Fidelity as a label-free SLO objective.} We bound the
    SLO attainment a cut can lose by the share of answers it changes, on
    the true answer distributions, which we estimate without labels or
    judge scores. Within a program whose later units add less, the
    program's own order alone maximizes this objective.
  \item \textbf{\sys.} We design and implement a practical serving layer that
    cuts every search against one load-tracking threshold and orders units
    across efforts and programs on one scale. It gates engine admission and
    attaches through a three-call API to any search program that ranks its
    units.
\end{itemize}

%% file: sections/02background.tex
\section{Background}
\label{sec:background}

\subsection{Test-Time Search}
\label{sec:bg-tts}

Test-time search generates many candidate solutions and lets a \emph{judge}, a trained
process reward model (PRM)~\cite{lightman2024verify,wang2024mathshepherd} or the
policy's own confidence~\cite{fu2026deepconf}, choose among them. It
comes in a variety of \emph{search programs} (\Cref{fig:programs}).
Best-of-$N$ samples independent
solutions~\cite{cobbe2021verifiers,wang2023selfconsistency}, while tree
search, such as beam search~\cite{snell2025scaling},
REBASE~\cite{wu2025inference}, and MCTS~\cite{qi2025rstar,wan2024alphazero},
grows each solution step by step. An aggregation rule, such as the judge's
pick or a majority vote, then turns the finished solutions into an answer.

All of these programs share three notions, a unit, a budget, and a rank.
A \emph{unit} is one generation, decoded and scored once by the judge. It
extends a partial solution by one step in tree search and is a whole
solution in Best-of-$N$. A knob sets each program's \emph{budget}, the 
amount of search it runs. It is the search width for beam search and REBASE, 
the number of chains for Best-of-$N$, and the 
number of rollouts for MCTS. A larger budget can improve accuracy~\cite{snell2025scaling}, 
but requires more computation and can increase latency~\cite{chen2026fasttts}.
Each program also assigns \emph{ranks} to its units. At budget $b$, it runs 
the units of ranks 1 through $b$. Beam search and REBASE rank the units 
of each step by their parents' judge scores, Best-of-$N$ ranks its chains in the order it
issues them, and MCTS ranks whole rollouts in run order, so a rollout's
units share its rank.  

\input{figures/02_programs}


\subsection{Serving Search Programs}
\label{sec:bg-serving}

An LLM serving system must run many programs at once on shared
engines~\cite{zheng2024sglang,lin2024parrot,luo2025autellix}. A serving
system for test-time search must therefore support many search programs
at once. Programs differ in how they choose which units to run
(\Cref{fig:programs}), and new ones keep
appearing~\cite{guan2025rstarmath,puri2025rollout,fu2026deepconf}. A
program turns one request into many engine calls, one per unit, and the
engine only schedules the calls it receives. A layer built around one
program's code would not carry over.

Calls from concurrent requests compete for the same engine capacity. A 
request’s search budget therefore determines its demand on resources 
shared with other searches. Requests may also ask for different
\emph{efforts}, as reasoning APIs offer~\cite{openai2026reasoning,anthropic2026effort}. 
Each effort, such as low, medium, or high, caps the request's budget.



%% file: figures/02_programs.tex
\begin{figure}[t]
  \centering
  \includegraphics[width=\columnwidth]{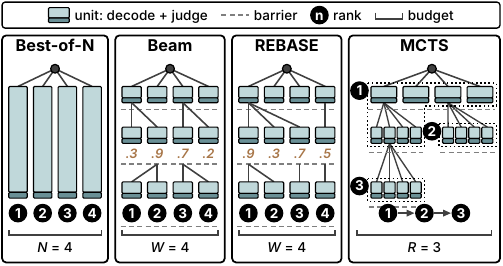}
  \caption{Four search programs. Orange numbers are judge scores; a dotted outline is one MCTS rollout.}
  \label{fig:programs}
  \vspace{-1em}
\end{figure}

%% file: sections/03motivation.tex
\section{Motivation}
\label{sec:motivation}

\subsection{Service-Level Objective for Test-Time Search}
\label{sec:motiv-objective}

Test-time search is slow by design. A search program runs many units of generation
and judging. At every step, it waits for all of them to finish before moving on to the next step. 
Each request therefore takes several times longer than a single generation, and longer still when many requests are served at once. 
Users accept this wait because they want a correct
answer. A search program's service-level objective (SLO)
should thus rest on correctness, not on latency alone.

The service provider bounds how long a request may take with a serving
deadline $D$.
Request $r$ receives the answer $\hat{a}_r$ that the program's own aggregation gives over
its finished solutions, at time $t_r$ after its arrival. With correct answer
$y_r$, the request meets the \emph{quality-aware
SLO}\footnote{Hereafter, ``SLO'' means the quality-aware SLO.} if its answer is both
correct and timely,
\begin{equation}
  \mathrm{SLO}_r \;=\;
  \underbrace{\mathbf{1}\{\hat{a}_r = y_r\}}_{\text{correctness}} \cdot
  \underbrace{\mathbf{1}\{t_r \le D\}}_{\text{timeliness}} .
  \label{eq:slo}
\end{equation}
Conventional LLM serving SLOs focus on token latency, such as the time
to first token and the time per output token~\cite{zhong2024distserve,agrawal2024sarathi},
and never check correctness. For search, the user waits for the final answer
and cares whether it is correct. Our SLO joins correctness
and timeliness per request: neither a fast wrong answer nor a late correct one counts.

\subsection{Observations}
\label{sec:motiv-obs}

The most straightforward way to serve test-time search gives each
request a static budget, a fixed amount of search set when it arrives,
and lets the engine schedule its calls. We ask three questions. Does 
one budget fit every load (\Cref{sec:motiv-time})? How much accuracy 
does a smaller budget give up (\Cref{sec:motiv-accuracy})? Can the 
judge's score tell which units to give up, without labels (\Cref{sec:motiv-program})?

\subsubsection{The Best Budget Changes with Load}
\label{sec:motiv-time}

How much search a request can afford changes with the load. All requests 
share the batches of one policy engine and one judge engine, so as 
more requests arrive, each step of a search takes longer. A search 
that would finish well before the deadline on an idle system
then runs out of time. At the deadline, the request must answer from 
the solutions it has finished. A larger budget can therefore leave 
fewer completed solutions to aggregate and reduce answer accuracy.

We serve REBASE and beam search on P1 (\Cref{tab:pairs}) at budgets 4,
8, and 16 under rising load (\Cref{fig:motiv-width}). As the load
grows, a large budget finishes fewer of its searches by the deadline,
and its SLO attainment falls below that of a small one. At 6\,req/s,
REBASE at budget 16 completes 1.3\% of its searches. 
Searches that cannot finish continue to consume engine capacity 
until their deadline and delay other requests. The largest budget
is best only near idle.

Existing systems for test-time search do not make this load-dependent budget 
decision. Dynasor~\cite{fu2025dynasor} stops a search once its intermediate answers agree, 
but it does not change the amount of search with load. SPEX~\cite{zhong2026spex}, 
FastTTS~\cite{chen2026fasttts}, and SpecScale~\cite{jeong2026specscale} 
run children of scored nodes speculatively while a tree search waits 
for its slowest sibling. They help only on spare capacity, so their 
benefit vanishes under load.

\textbf{Implication.} No fixed budget fits every load. Under load, a
large budget spends its work on search that does not finish by the
deadline.

\input{figures/03_motiv-width}

\subsubsection{Accuracy Grows Sublinearly with Budget}
\label{sec:motiv-accuracy}

Under load, search must shrink, and the accuracy it gives up affects SLO attainment. 
A search answers from the solutions produced by the units it ran, 
so a smaller budget can forgo the accuracy gains that additional search 
would have provided. Accuracy, however, does not generally grow in proportion 
to the budget, as additional units tend to contribute smaller gains as the budget 
increases. How quickly these gains diminish depends on the program, the 
policy, and the judge~\cite{snell2025scaling,wu2025inference}.


We measure each program's accuracy without a deadline, where every
search finishes, at budgets of 1 to 16 units on calibration problems of
each pair (\Cref{fig:gain-shape}). Accuracy rises quickly over the 
first few units and then flattens. On P1, increasing the budget from 
1 to 4 yields 65\% to 75\% of the accuracy gain obtained by increasing 
it from 1 to 16. These results suggest that cutting a request’s lowest 
ranks can retain much of the full-budget accuracy. Where the gain 
flattens depends on the program, the model, and the dataset.

\textbf{Implication.} Cutting the lowest ranks can reduce work with 
limited accuracy loss, but the loss varies across programs and policy–judge pairs.


\input{figures/03_gain-shape}

\subsubsection{Labeled Calibration Limits Practical Deployment}
\label{sec:motiv-program}

A cut must know what each unit adds to accuracy, yet a serving system
never sees whether an answer is correct. 
Judge scores provide useful guidance for search, but remain imperfect proxies 
for correctness.
PRMs can misjudge deeper reasoning steps and, when used to 
select answers, can underperform majority voting~\cite{cinquin2025limits,feng2025prmnecessary}.
Selecting from more candidates can also amplify reward-model errors. Higher 
scores need not lead to better answers, and stronger optimization against 
the judge can reduce answer quality~\cite{gao2023overoptimization,khalaf2025rewardhacking}.

We examine how reliably judge scores indicate correctness across programs and policy–judge pairs.
We bin the scores of all chains and leaves in the calibration runs of P1 to P3 and count how 
often each bin is correct (\Cref{fig:judge-score}(a)). Middle scores overstate correctness. Best-of-N chains 
scored 0.6 to 0.9 are correct only 33\% to 64\% of the time. The judge also ranks a problem’s 
candidates with different skill across programs and pairs (\Cref{fig:judge-score}(b)). Scores thus provide 
guidance, but their numerical interpretation and ranking reliability depend on the setting.

Reading a score as a value would thus need a map from score to
correctness for every program and pair, fitted on labeled problems.
Existing systems read scores without such a map or fit one offline.
SPEX and FastTTS select speculative branches by judge
score~\cite{zhong2026spex,chen2026fasttts}. Dynasor offers an optional
profiler that calibrates its certainty thresholds on labeled
data~\cite{fu2025dynasor}, and HedgeTune tunes inference-time selection
against reward hacking on a ground-truth dataset~\cite{khalaf2025rewardhacking}.

\textbf{Implication.} Judge scores mean different things across
programs and pairs, and fitting them needs labels that the target
workload may lack. A value must instead come from what the server sees
online, the order a program gives its units and the answers it returns.





\input{figures/03_judge-score}

\subsection{Design Goals}
\label{sec:motiv-challenges}

The observations set three goals for serving test-time search.
\begin{itemize}[nosep,leftmargin=*,before=\vspace{-.5\parskip}]
    \item \textbf{Load-adaptive (G1).} Each search must be cut as the load
changes, step by step while it runs instead of once when it arrives
(\Cref{sec:motiv-time}).
    \item \textbf{SLO-driven (G2).} The cut must fall where it costs the least SLO attainment. Across all requests, it should drop first the units whose removal loses the least accuracy (\Cref{sec:motiv-accuracy}).
    \item \textbf{Practical (G3).} The cut must work online and without labels, and serve any program that ranks its units, without modification (\Cref{sec:motiv-program}).
\end{itemize}

%% file: figures/03_motiv-width.tex
\begin{figure}[t]
  \centering
  \includegraphics[width=\columnwidth]{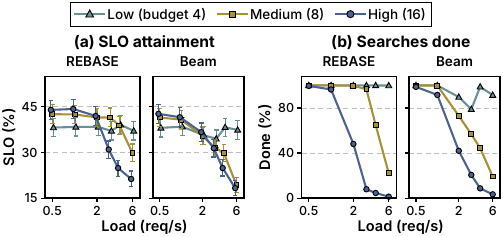}
  \caption{REBASE and beam search at fixed budgets under load (P1): (a) SLO attainment; (b) share of searches done by $D$.}
  \label{fig:motiv-width}
  \vspace{-1em}
\end{figure}

%% file: figures/03_gain-shape.tex
\begin{figure}[t]
  \centering
  \includegraphics[width=\columnwidth]{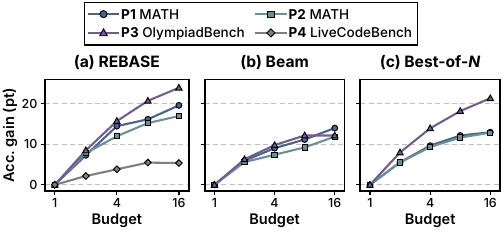}
  \caption{Accuracy gained over a budget of one unit, without load.}
  \label{fig:gain-shape}
  \vspace{-1em}
\end{figure}

%% file: figures/03_judge-score.tex
\begin{figure}[t]
  \centering
  \includegraphics[width=\columnwidth]{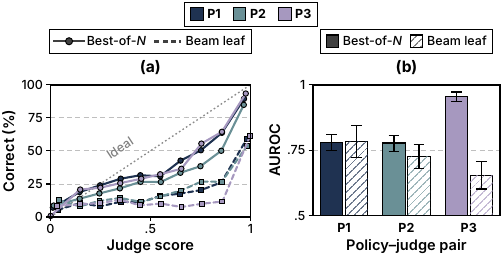}
  \caption{The judge's score against correctness: (a) share correct by score; (b) AUROC within a problem.}
  \label{fig:judge-score}
  \vspace{-1em}
\end{figure}

%% file: sections/04design.tex
\section{\sys Design}
\label{sec:design}

\label{sec:design-overview}

\input{figures/04_overview}
\input{figures/04_fidelity-accuracy}

\sys is a serving layer between search programs and the LLM serving
engine, and changes the code of neither. Its goal is to answer as many
requests as possible correctly and on time. The server, however, sees
no correct answers, so it cannot tell directly how much accuracy a cut
loses. \sys therefore cuts by \emph{fidelity}, how closely the served
answers follow the program's own (\Cref{sec:design-objective}).
\Cref{tab:notation} in the appendix lists the notation.

\Cref{fig:overview} shows how \sys serves a request. A program attaches
through three calls, \progfn{propose}, \progfn{update}, and
\progfn{answer}, and keeps its own selection and aggregation
(\Cref{sec:app-api}).\label{sec:design-interface} It proposes its units
in rank order, and \sys values each unit by a curve $m(k)$ over ranks,
$1/k$ by default (\circzero). \textbf{At every step,} \sys orders the
proposed units of all requests by value (\ding{172}), keeps those whose
value reaches a threshold $\lambda$ (\ding{173}), and admits the kept
units to the engine in order, at most $C$ at a time (\ding{174}).
\Cref{sec:design-objective} models the quality-aware SLO with fidelity
and derives the value curve (G2, G3). \Cref{sec:design-online} orders,
cuts, and admits units as the load changes (G1, G2).
\Cref{sec:design-value} describes an optional curve measured from a
program's own answers, without labels (G3).

\subsection{Modeling the Quality-Aware SLO}
\label{sec:design-objective}

\paragraph{What a cut costs.} At every step, \sys cuts each search to
the units its program would run first. A search cut from $B_{\max}$ to
$b$ units is therefore the same program run at budget $b$. If it
finishes by the deadline, it meets the SLO as often as the program is
correct at $b$. The cost of a cut is thus the accuracy lost as the
budget falls from $B_{\max}$ to $b$.

\paragraph{Fidelity.} Measuring this loss needs correct answers, which
a server never sees online (\Cref{sec:motiv-program}). \sys therefore
asks a different question. Instead of whether the answer at budget $b$
is correct, it asks whether the answer is one the program gives at
$B_{\max}$. A program does not always return the same answer. The policy
generates different candidates on each run, and the program selects among
them. Over many runs, the program thus returns each answer some share of
the time, and its accuracy is the share that is correct. A search at
budget $b$ that returns each answer as often as at $B_{\max}$ is then
correct as often, whichever answer is correct. The agreement of the two,
their \emph{fidelity}, thus stands in for accuracy.

Formally, running the program alone $M$ times on problem $q$ gives a
\emph{reference distribution} $P_{\mathrm{ref},q}$ over final answers,
grouped by equivalence, and serving it under load gives a \emph{served
distribution} $P_{s,q}$. A run without an answer matches nothing. The
fidelity over a problem set $Q$ is the mean overlap of the two on the
answers $\mathcal{A}_q$ that runs return,
\begin{equation}
  \mathrm{fid} \;=\; \mathbb{E}_{q \in Q} \sum_{a \in \mathcal{A}_q}
  \min\bigl(P_{s,q}(a),\, P_{\mathrm{ref},q}(a)\bigr).
  \label{eq:fidelity}
\end{equation}
Fidelity is 1 when the two distributions agree and 0 when they share no
answer. Measured from finitely many runs, it falls short of the true
overlap even without load. If a problem's answers split evenly between
12 and 15, the true overlap of two unloaded runs is 1, yet two pairs of
runs that return \{12, 12\} and \{12, 15\} overlap by 0.5. The overlap
measured between two disjoint sets of unloaded runs is the \emph{noise
floor} $\mathrm{fid}_0$, which lies below 1 for this reason.

Fidelity tracks accuracy. Across 13 calibrated workloads, fidelity and
accuracy rank the budgets the same way. Their rank correlation is 0.90
after dividing each workload by its noise floor and 0.74 on raw values
(\Cref{fig:fidelity-accuracy}(a)). Dividing by the noise floor, 0.28
to 0.73 across workloads, removes this shortfall.

\paragraph{Fidelity curve.} A cut lowers fidelity. With fewer units,
the program selects from fewer candidates, and its selection sometimes differs
from the one it makes at full budget. The fidelity of the program alone
at budget $b$, against itself at $B_{\max}$, is its \emph{fidelity
curve} $F(b)$, with $F(B_{\max}) = \mathrm{fid}_0$. What a cut or load
gives up is the \emph{fidelity gap},
\begin{equation}
  \Delta\mathrm{fid} \;=\; \mathrm{fid}_0 - \mathrm{fid}.
  \label{eq:fid-gap}
\end{equation}
For a search cut to $b$ units, the gap is $F(B_{\max}) - F(b)$. Cutting
a search from 16 units to 8 gives up $F(16) - F(8)$, and from 8 to 4 a
further $F(8) - F(4)$.

\paragraph{Fidelity bounds the SLO loss.} A served answer can turn from
correct to wrong only where it departs from the program's own. An answer
that misses the deadline counts as none and matches nothing. On each
problem, the served search thus returns the correct answer less often
than the program alone by at most the share of answers that depart.
Averaged over problems, on the true answer distributions,
\begin{equation}
  \mathbb{E}_{r}\bigl[\mathrm{SLO}_r\bigr] \;\ge\;
  \mathrm{Acc}^{*}_e - (1 - \mathrm{fid}),
  \label{eq:fid-bound}
\end{equation}
where $\mathrm{Acc}^{*}_e$ is the program's \emph{unloaded accuracy} at
effort $e$, the request's budget ceiling (\Cref{sec:bg-serving}). Load
can thus lower SLO attainment below the unloaded accuracy by no more
than $1 - \mathrm{fid}$. Without a cut or load, the two distributions
agree, $\mathrm{fid} = 1$, and the bound is $\mathrm{Acc}^{*}_e$ itself.
\sys estimates the fidelity a cut gives up by the measured gap
$\Delta\mathrm{fid}$, which removes the shortfall of finite runs
(\Cref{sec:app-fidelity}). On P1, the attainment lost under load stays
within $\Delta\mathrm{fid}$ up to sampling noise
(\Cref{fig:fidelity-accuracy}(b), \Cref{sec:eval-fidelity}). The bound
is also conservative. It counts every changed answer as lost, even one
that turns from wrong to right. This caution touches only the bound,
since the default cut never reads fidelity values while it serves.

\paragraph{Objective.} The bound turns fidelity into an objective for
the cut. With the measured gap in place of $1 - \mathrm{fid}$, a request
admitted on time and run at budget $b$ meets the SLO with probability at
least about $\mathrm{Acc}^{*}_e - (F(B_{\max}) - F(b))$. As
$\mathrm{Acc}^{*}_e$ does not depend on the cut, raising the total
fidelity raises a label-free lower bound on the requests that meet the
SLO. The $k$-th unit adds $g(k) = F(k) - F(k-1)$ to it, its
\emph{marginal fidelity}, and a cut gives up the $g$ of the units it
drops. In one step with $n$ requests in flight and room for $C$ units,
a cut thus chooses the budgets to
\begin{equation}
  \max_{b_1,\dots,b_n} \sum_{r=1}^{n} F_r(b_r)
  \quad \text{s.t.} \quad \sum_{r=1}^{n} b_r \le C,
  \label{eq:objective}
\end{equation}
where $F_r(b) = \sum_{k \le b} g_r(k)$ is the fidelity curve of request
$r$'s program and effort. When every $g_r$ never rises with $k$ and units cost alike, keeping the
$C$ units of largest $g$ solves it~\cite{fox1966marginal} (Propositions~1--3 in
\Cref{sec:app-value-theory}). A cut thus
needs a value per unit, its marginal fidelity, yet $g$ is unknown while
serving.

\paragraph{From marginal fidelity to ranks.} A request's gain depends
on its problem and current search state, which the server cannot
evaluate directly. We therefore model it by a fidelity curve averaged
over the problems of one program and effort, a \emph{class}, so the
requests of a class share one marginal fidelity curve $g$. If $g$ is
non-increasing, as measured curves are (\Cref{sec:app-value-theory}),
and units cost alike, comparing units within a class needs only their
ranks. Any value curve $m(k)$ that falls strictly with rank, $1/k$
included, keeps the order of ranks. It thus yields an allocation that
maximizes \Cref{eq:objective}, up to choices among units of equal
marginal gain (Proposition~3 in \Cref{sec:app-value-theory}). Within a
class, $1/k$ need not estimate how large marginal fidelity is. It only
implements the rank order that this allocation needs. \sys never reads
a judge score as a value or compares scores across requests. It follows
only the order a program already imposes on its own units. The model
looks at one step at a time, and \Cref{sec:app-fidelity} discusses
where this makes it approximate.

\paragraph{Why $1/k$ by default.} Across classes, the size of $m$ also
matters. \sys uses $m(k) = 1/k$ by default, because a curve averaged
over many problems can approach a logarithm. On one problem, fidelity
rises until the search reaches the answers the program settles on, and
stays flat after. Problems settle at different budgets. If these
budgets spread about evenly on a log scale, then the average curve
grows approximately with $\log b$, and its marginal gain at rank $k$ is
approximately $1/k$. $1/k$ is thus most likely to fall short where the
classes served differ in how much each added unit gains, in shape or in
scale, as when one class holds many problems that no budget solves
(\Cref{sec:eval-curve}).

\subsection{\sys{} Runtime}
\label{sec:design-online}

\sys turns the objective of \Cref{sec:design-objective} into one order
over all units in flight, one threshold that cuts them, and admission
in that order (\Cref{fig:overview}).

\paragraph{Order (\ding{172}).}
\label{sec:design-order}
\label{sec:design-effort}
\sys puts the proposed units of all requests in one order by value,
which both the cut and the admission queue follow. Within a request,
every prefix of the program's order must be its own plan at that
budget. If a program splits a step's budget among candidates, \sys
lists each unit when the split first adds it (\Cref{sec:app-nested}).
Across requests, units of one program and effort compare by rank alone.
Efforts and programs need two adjustments.

Across efforts, a high-effort request's later units add the least. \sys
therefore reads the curve at each request's effort, stretching the
request's ranks over the full curve,
\begin{equation}
  v_r(k) \;=\; m\bigl(\lceil k\,B_{\max} / B_{e_r} \rceil\bigr),
  \qquad k \le B_{e_r},
  \label{eq:effort-value}
\end{equation}
where $B_{e_r}$ is the budget ceiling of effort $e_r$. While $\lambda$
stays below the value of a low-effort request's first unit, every
request keeps about the same share of its ceiling. Under overload,
$\lambda$ can rise above that value. Low-effort requests then wait
while higher efforts run, so \sys gives up low effort first, by design
(\Cref{sec:eval-mix}).

Across programs, ranks differ in engine time. A rank is one generation
in a program that runs whole solutions, but one generation at every step
in a program that extends solutions step by step. \sys therefore divides
each program's values by the engine time of its rank. It measures each
generation's engine time while serving, from admission to the end of
generation and without the judge, as a moving average. Where a rank
spans steps, it multiplies this time by the program's mean depth over
recent requests. The costs are rescaled to average one over the
programs served, so a single program sees no change. The threshold then
ranks units by gain per unit of engine time. This greedy heuristic need
not maximize \Cref{eq:objective} when units cost differently. Units of
equal value keep their arrival order, and a shift in the mix of
programs or efforts moves only the threshold.

\paragraph{Search cut (\ding{173}).}
\label{sec:design-threshold}
A proposed unit is kept only if its value reaches the threshold
$\lambda$. The rest are dropped for this step, and the program continues
with fewer. \sys keeps a pool $P$ of all units in flight, whether
running, being judged, queued, or just proposed. It sets the threshold
to the $C$-th largest value in $P$, or to zero if fewer than $C$ units
compete,
\begin{equation}
  \hat{\lambda} \;=\; v_{(C)}(P).
  \label{eq:threshold}
\end{equation}
Only the $C$ most valuable units in flight thus clear it. In terms of
\Cref{eq:objective}, $\lambda$ serves as the multiplier of the capacity
constraint, the value of one more unit of room.

$C$ is the number of units at which the engine reaches its peak
throughput, so the kept units fill the engine. \sys finds $C$ at run
time by a hill-climb (\Cref{sec:design-capacity}). $C$ moves in the
direction that raises measured throughput, and shrinks when throughput
does not change. If $C$ exceeds the engine's own limit on running
sequences, the excess waits inside the engine in value order. The pool
counts a unit until the judge scores it, so a workload bound by the
judge also fills it (\Cref{sec:app-threshold-ablation}). A unit runs to
its end once it enters, so \sys smooths $\lambda$ over one step
(\Cref{sec:app-threshold}).

Under load, $\lambda$ rises, and each request loses its last-ranked
units first. Its rank-1 unit has its highest value and is cut last. If
even that unit falls below $\lambda$, the request waits for the next
step instead of being dropped. When the engine has room,
$\lambda = 0$, and every request runs its full budget. As $\lambda$ is
computed from the units in flight, it follows the load within tens of
seconds (\Cref{fig:timevary}), with no budget fixed in advance.

Some programs search until they have finished a set number of
solutions, their budget. For such a program, \sys sets the budget at
each step to $K_t$, the largest rank whose value reaches $\lambda$. A
request stops once it has finished $K_t$ solutions, which frees
capacity for others (\Cref{sec:app-threshold-ablation}). With $K_t$
held fixed, the request runs the same program at budget $K_t$, so the
cut still leaves the same program at a smaller budget.

\paragraph{Admission (\ding{174}).}
\label{sec:design-spec}
Kept units wait in one client queue in value order. They enter the
engine at most $C$ at a time, with their value as engine priority, and
a running unit is never stopped. Ordering alone does not shrink the
work, since the engine runs every unit it is given. The cut is what
keeps the queue short (\Cref{sec:eval-cut}). The cut does not read
deadlines. A request stops at its deadline, or once no further step can
end before it, but a request with little time left gets no priority.
This keeps the cut to each program's order, and we leave slack-aware
cuts to future work (\Cref{sec:eval-limits}). At a zero threshold,
\sys fills idle engine slots with speculative
children~\cite{zhong2026spex,chen2026fasttts} at the lowest priority
(\Cref{sec:app-spec}).

\subsection{Measured Curve}
\label{sec:design-value}
\label{sec:design-offline}
\label{sec:design-update}

Where classes differ in how much each added unit gains, \sys can replace $1/k$ with a curve
measured from each class's own answers. It runs the program without
load on unlabeled problems, at a few budgets up to $B_{\max}$. At each
budget $b$, it measures the fidelity $F(b)$ of the answers to those at
$B_{\max}$ (\Cref{eq:fidelity}), and uses the rise of $F$ per unit as
$m(k)$. No labels are needed, since fidelity compares a program's
answers only with its own. With an exact verifier, a budget's answer is correct
once any of its units verifies, and a problem that no budget solves
adds the same amount to $F$ at every budget. The increments of $F$ thus
equal those of accuracy, and the curve is the class's own gain in
pass@$b$. Within one class, the measured curve cuts
as $1/k$ does, up to ranks of equal value (Proposition~3). It changes
the cut only across classes, where it decides whose next unit runs
first. \Cref{sec:app-curve} details how the curve is calibrated and
what the calibration costs.

%% file: figures/04_overview.tex
\begin{figure*}[t]
  \centering
  \includegraphics[width=\textwidth]{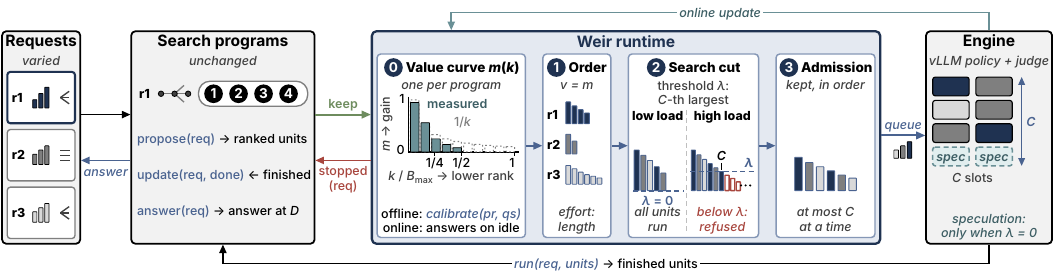}
  \caption{\sys overview. Each program's units are valued by its curve $m(k)$ (\circzero), ordered by value (\ding{172}), kept if their value reaches $\lambda$, the $C$-th largest in flight (\ding{173}), and admitted in order (\ding{174}). The curve is $1/k$ by default (dashed) or the measured marginal fidelity.}
  \label{fig:overview}
  \vspace{-1em}
\end{figure*}

%% file: figures/04_fidelity-accuracy.tex
\begin{figure}[t]
  \centering
  \includegraphics[width=\columnwidth]{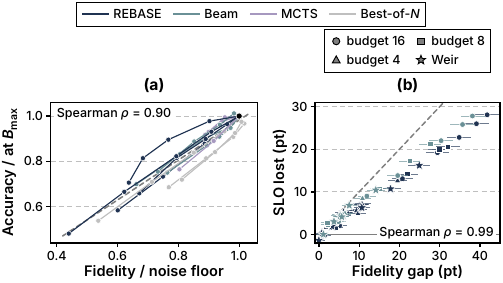}
  \caption{Fidelity and accuracy: (a) accuracy against fidelity without load, each relative to the cell's value at $B_{\max}$ (fidelity: its noise floor), one line per calibrated cell of P1 to P4 (dashed: fit); (b) attainment lost under load against the fidelity gap, P1 (dashed: equal).}
  \label{fig:fidelity-accuracy}
  \vspace{-1em}
\end{figure}

%% file: sections/05implementation.tex
\section{Implementation}
\label{sec:impl}
\label{sec:eval-impl}

\sys is a client-side layer of about 600 lines of Python over an unmodified
vLLM~0.19.1~\cite{kwon2023vllm}, with the policy and the judge on separate
servers. It operates in front of the engine for portability, as it needs only
request priorities and aborts, which common engines provide, and the same
rule could also run inside an engine's scheduler. Each unit is one
generation request and one judge request, sent
with the unit's value as its priority and cancelled by aborting it.

One asynchronous event loop maintains the active unit pool, computes the
clearing threshold $\lambda$, drives the hill-climbing capacity search for
$C$, and dispatches admitted units from a priority queue. Because every
control-plane update touches only in-flight metadata in memory and never
blocks on model execution, the coordinator adds at most 0.37\% to the
critical path of a search step (\Cref{sec:eval-overhead}). When a request
reaches its deadline or a speculative branch is superseded, \sys aborts the
corresponding HTTP request so vLLM immediately frees its KV blocks. We also
reimplemented all four search programs on this runtime
(\Cref{sec:eval-setup}), each attaching through the three-call API
(\Cref{sec:app-api}) so that every evaluated system runs identical search
code.

%% file: sections/06evaluation.tex
\section{Evaluation}
\label{sec:eval}

\label{sec:eval-setup}

We test the three goals of \Cref{sec:motiv-challenges}.
\Cref{sec:eval-load} asks whether \sys adapts to rising and
time-varying load (G1). \Cref{sec:eval-mixed} asks whether \sys
serves diverse workloads as a general serving system should, with
mixed efforts, mixed programs, and pairs without a PRM. \Cref{sec:eval-analysis} asks whether the cut falls where it costs
least (G2), where the default $1/k$, which needs no labels or
calibration (G3), falls short, and what \sys adds to each step.

\noindent\textbf{Testbed.}\, All runs use NVIDIA H100 80\,GB GPUs and vLLM~0.19.1.
The policy and the judge of a pair run on separate GPUs, and no other run
shares them. P2's 34B policy spans two GPUs. P4 uses the policy
itself as the judge and runs on a single GPU, as does P5. P6 runs its policy on a
single GPU and checks proofs on CPUs. Every policy engine runs at
most 128 concurrent sequences, the smallest limit at which a saturating
load reaches peak throughput. The same limit applies to every system
compared.

\noindent\textbf{Models and datasets.}\, We serve six policy--judge pairs
(\Cref{tab:pairs}), built from Llemma~\cite{azerbayev2024llemma} and its
reward model~\cite{sun2024easytohard},
Qwen2.5-Math~\cite{yang2024qwen25math} and its
PRM~\cite{zhang2025lessons}, Qwen2.5-Coder~\cite{hui2024qwen25coder},
Qwen3~\cite{yang2025qwen3} in thinking mode,
and DeepSeek-Prover-V2~\cite{ren2025deepseekprover} with a
Lean server~\cite{santos2025kimina}, on MATH-500~\cite{hendrycks2021math,lightman2024verify},
OlympiadBench~\cite{he2024olympiadbench},
LiveCodeBench~\cite{jain2025livecodebench},
miniF2F~\cite{zheng2022minif2f}, and
PutnamBench~\cite{tsoukalas2024putnambench}.

\noindent\textbf{Load and metrics.}\, Each run serves every problem once (at most
500) under Poisson arrivals. On P1 to P3, we run two arrival streams (four for
Best-of-$N$ on P3) across five request rates from light load to overload. On P4
to P6, we evaluate three request rates (two streams on P4 and P6, one stream on
P5 with $n = 250$ problems). The deadline is $D = \kappa\,T_{\mathrm{ref}}$,
where $T_{\mathrm{ref}}$ is the program's P90 latency at its high
budget, one request at a time, and $\kappa = 2$ unless noted. We report SLO attainment pooled over the streams
with 95\% intervals from a bootstrap over requests within each stream
(2,000 draws). Differences resample the same requests for both arms.
In mixed traffic, low, medium, and high effort cap a request at 4, 8,
and 16 units, in equal shares. There, we report each class's
\emph{retention} $R_c$, its attainment over its unloaded accuracy,
which we estimate from its static budget at the lightest load.

\input{tables/06_pairs}

\noindent\textbf{Search programs.}\, We serve four search programs, each with its
own selection and aggregation, namely \emph{REBASE}~\cite{wu2025inference},
\emph{beam search}~\cite{snell2025scaling},
\emph{rStar-MCTS}~\cite{qi2025rstar} without its answer discriminator, and
\emph{Best-of-$N$}, which returns the chain with the
highest product of step scores. Each attaches through the API of
\Cref{sec:design-interface} without changes to its search
(\Cref{sec:app-programs}).

\noindent\textbf{Baselines.}\, The maximum budget $B_{\max}$ is 16 units (20
rollouts for MCTS). We compare against three systems, each at budget 16 on the same
engines and programs (\Cref{sec:app-baselines}).
\emph{Dynasor}~\cite{fu2025dynasor} stops a request once its answers
agree (REBASE, MCTS). \emph{SPEX}~\cite{zhong2026spex} speculates on
the children of scored nodes (REBASE, beam search, MCTS).
\emph{FastTTS}~\cite{chen2026fasttts} speculates in idle slots (beam
search). A \emph{static} system runs each program at 4, 8, or 16 units (5, 10, or 20
rollouts for MCTS). Under time-varying load, a \emph{load switch} selects the
budget at arrival from the recent arrival rate, and an \emph{in-flight share}
selects it from the requests currently in flight.

\noindent\textbf{\sys settings.}\, \sys values units by $1/k$ by
default. For \Cref{sec:eval-load}, each program's curve is also
calibrated once per pair on unlabeled problems disjoint from the test
set, in 0.2 to 12 GPU-hours per program (\Cref{sec:app-offline-cost}),
and \sys serves with it. \Cref{sec:eval-curve} compares the two. With
REBASE and
beam search, \sys speculates at a zero threshold (\Cref{sec:app-spec}).

\subsection{SLO Attainment under Load}
\label{sec:eval-load}
\label{sec:eval-e2e}
\label{sec:eval-deadline}
\label{sec:eval-capacity}

\input{figures/06_e2e-rate}

\Cref{fig:e2e-rate} shows the SLO attainment of four programs on P1 to
P3, from light load to overload. \sys serves all four programs. Each
baseline supports only some of them, and none covers Best-of-$N$ with
judge selection. Once the load grows, \sys outperforms Dynasor, SPEX,
and FastTTS and attains up to twice as much with REBASE and beam search.
The baselines keep the full budget regardless of load by design, while
\sys sizes each search to the load. This gap thus reflects load
awareness, and the comparison with the best static setting below
isolates the cut itself. With MCTS, which answers from its best result so far when the deadline
stops it, cutting gains less. On P1 from 6\,req/s, Dynasor and SPEX
attain up to 16\% and 22\% less than \sys, relative to its
attainment, and on P2 and P3 every system lies within 10\% of it. \sys
with REBASE and beam search also returns sooner, with its P50 within a
third of the deadline on P1 and P2 at the highest load
(\Cref{sec:app-latency}).

\noindent\textbf{Against the best static setting.}\, \sys tracks the high
static budget at light load and the low one under overload. The strips
of \Cref{fig:e2e-rate} compare \sys with the best static setting at
each load, selected on one stream and scored on the remaining streams.
Across the 60 points, the difference is $-2.1$ to $+2.9$ points, and none
of the 95\% intervals lies below zero. In short, \sys keeps pace with
the best static setting at every load, which a static server could select
only if it knew the load.

\noindent\textbf{Deadline scale.}\, \Cref{fig:e2e-kappa} varies the
deadline scale $\kappa$ from 0.5 to 3 for REBASE on P1 at 3 and 6\,req/s.
From $\kappa = 1$ on, \sys stays within 2.7 points of the best static
setting in hindsight, and above Dynasor and SPEX at nearly every
deadline. At 6\,req/s, it attains 2.0 to 2.5 times as much as both. At
3\,req/s, both fall as the deadline grows past $\kappa = 1$, Dynasor to
31.9\% at $\kappa = 3$, while \sys holds at 40\% to 43\%. Only at
$\kappa = 0.5$, a 7\,s deadline, does \sys fall below the best static budget,
by 2.1 points at 3\,req/s and 1.7 points at 6\,req/s. Requests then leave
so soon that few units compete, and the threshold stays low; the deadline
stops 65\% and 57\% of requests before they finish. A
longer deadline lets each search run longer, but it also keeps requests
in flight longer and so raises the load.

\input{figures/06_e2e-kappa}

\noindent\textbf{Time-varying load.}\,
\label{sec:eval-timevary}
\Cref{fig:timevary} varies the load on P1 with REBASE, and \sys serves
with $1/k$. Across both profiles, \sys outperforms every fixed budget and
matches a label-tuned, oracle-window load switch without labels, a rate
table, or a window parameter. In (a), requests arrive at a fixed
2\,req/s, and their work changes every 60\,s, between easy and hard MATH
problems~\cite{hendrycks2021math}. \sys attains 3.2 points more than a
static budget selected on one stream and scored on the other (95\% CI:
1.6 to 4.9). Against the best budget in hindsight (high), it gains 2.2
points (0.6 to 3.7): $-0.4$ points on easy problems ($-2.4$ to $+1.6$)
and $+5.6$ points on hard ones (3.3 to 8.2). When hard problems arrive, the units in
flight grow, $\lambda$ rises, and each search narrows. A rate-triggered
switch cannot see the change in work at a fixed arrival rate, and only
because short-window Poisson fluctuations mix widths does a 5 or 10\,s
switch keep pace with \sys ($+0.7$ points, $-0.8$ to $+2.1$).

In (b), the rate steps among 1, 3, and 6\,req/s. Each static budget falls
behind at some rate, while \sys stays within 1.3 points of the best
static budget at every rate. Overall, \sys attains 1.7 points more than
the best fixed budget in hindsight (low; 95\% CI: 0.0 to 3.3). Dynasor and SPEX keep
the full budget and fall with the high static budget whenever the load
reaches 6\,req/s. A rate-based switch is sensitive to its window: with a
30\,s window, its rate estimate lags each change and it falls 4.7 points
behind \sys (3.1 to 6.3), below even the low static budget. The
threshold instead reads the units already in flight and follows each
change within tens of seconds (\Cref{fig:timevary}, bottom). Only when
given switching rates tuned on labels and a 5 or 10\,s window chosen for
this profile does the load switch match \sys ($-1.1$ points, $-2.6$ to
$+0.5$, and $+0.5$ points, $-1.0$ to $+2.0$).

\input{figures/06_timevary-both}

\subsection{Serving Diverse Workloads}
\label{sec:eval-mixed}
\label{sec:eval-general}

\input{figures/06_mix-both}

A general serving system serves many kinds of requests at once, not one
program tuned for one model. We test \sys along three axes. Requests
ask for different efforts, programs spend different engine time per
unit, and some pairs have no PRM.

\noindent\textbf{Mixed efforts.}\,
\label{sec:eval-request}
\label{sec:eval-mix}
\Cref{fig:mix}(a) runs three efforts in equal shares on P1 with
REBASE. At the highest load, \sys keeps 71\% to 96\% of each effort's
unloaded accuracy, against 44\% to 56\% under a static budget per
effort. Dynasor, which has no notion of effort, keeps only 20\% of high
effort (\Cref{sec:app-mix-class}). Putting high effort ahead costs up
to 4.3 points over all requests against ignoring effort
(\Cref{sec:app-effort-rule}). One threshold thus serves all efforts and
puts high effort ahead.

\noindent\textbf{Mixed programs.}\, \Cref{fig:mix}(b) mixes
REBASE and Best-of-$N$ on P1, on eight arrival streams. At 10\,req/s,
a static budget per program keeps 94\% of Best-of-$N$'s unloaded
accuracy but only 24\% of REBASE's. \sys keeps 80\% of REBASE's and
79\% of Best-of-$N$'s, and attains 8.3 points more over all requests
(95\% interval 6.9 to 9.7). At 4\,req/s, the difference is $-0.1$
points ($-1.3$ to $+1.0$). The engine-time factor
(\Cref{sec:design-order}) puts the units of both programs on one scale
and keeps their retention even. One threshold thus serves programs
whose units cost different engine time.

\noindent\textbf{Beyond math with a PRM.}\, We evaluate three pairs that
have no PRM: code generation (P4) and a reasoning model in thinking mode (P5),
both using the policy's own confidence (\Cref{fig:general}), and theorem proving
with an exact verifier (P6, \Cref{fig:lean}). On P4, at the highest load, \sys
on $1/k$ attains 4.0 points more than a static setting selected on one stream and
scored on the other (95\% CI: 1.7 to 6.3), gaining on code without a PRM.
On P5, Qwen3-8B generates long thinking chains (up to 16,384 tokens) under
Best-of-$N$ on 250 OlympiadBench problems, saturating the GPU's KV cache well
below 128 concurrent sequences. Runtime capacity search adapts $C$ to 24--31
chains. Narrowing from 9.0 to 2.3 chains per request, \sys on $1/k$ holds SLO
attainment at 68.8\%, 67.2\%, and 66.4\% from 72 to 288\,req/h, while the high
and mid static budgets drop to 19.6\% and 42.4\%. At 288\,req/h, \sys attains
3.6 points more than even the low static budget ($-1.2$ to $+8.4$).

P6 serves theorem proving with an exact verifier (\Cref{fig:lean}), where the policy writes whole proofs and Lean checks them, on miniF2F
and PutnamBench in equal shares. A unit of Best-of-$N$ is one proof
attempt, with at most 16 per request, and a request stops at its first
verified proof. The curve and the static budgets come from theorems apart
from the test set. At 2.5, 5, and 10 times the load that 16 attempts
sustain, \sys attains 32\%, 31\%, and 29\% on $1/k$, and 33\%, 34\%, and
33\% with the measured curve (\Cref{sec:eval-curve}).

\input{figures/06_general}

\input{figures/06_cut-priority}

\subsection{Analysis}
\label{sec:eval-analysis}
\label{sec:eval-overhead}
\label{sec:eval-spec}
\label{sec:eval-cut}

\noindent\textbf{Cut and order.}\, \Cref{fig:cut-priority} separates the two
parts of \sys, the cut and the order, on P1 with REBASE at budget 16.
It runs the order without a cut, the cut with units in random order,
and both (\sys). At 6\,req/s, each alone outperforms the static budget, and
\sys reaches 40\%, 3.4 points above the cut alone (95\% CI: 0.2 to
6.6). Only \sys concentrates slot-time on the top ranks as the
load rises, directing 95\% to ranks 1--4 at 6\,req/s, while the cut alone spreads
it as the static budget does. The cut thus sets how many units run, and the
order which ones.

\noindent\textbf{When $1/k$ can fall short.}\,
\label{sec:eval-curve}
\label{sec:eval-accuracy}
Within one class, $1/k$ cuts as well as any curve that falls with rank
(\Cref{sec:design-objective}). Across classes, it can fall short where
they differ in how much each added unit gains. On the programs of \Cref{sec:eval-load},
the measured curve changes attainment against $1/k$ by $-0.45$ points
pooled over ten blocks of programs and loads ($-1.05$ to $+0.15$,
\Cref{sec:app-curve-inv}). On P1 and P3 in \Cref{fig:e2e-rate}, $1/k$
differs from the measured curve by $-2.7$ to $+2.2$ points across 40
points, and 38 of their 95\% intervals cover zero. Of the other two, one
favors the curve (MCTS on P1 at 4\,req/s) and one $1/k$ (Best-of-$N$ on
P3 at 0.63\,req/s). We first relate the shortfall of $1/k$ to
the gap between the marginal gains of two classes, and then serve a mix in which one class is nearly unsolvable.

\noindent\textbf{Marginal gains and headroom.}\, Within one program, units
cost the same, so $1/k$ gives every class the same rank at every
$\lambda$. It thus serves as one budget for all classes, and what a curve
can add is the value of giving classes different budgets. A departure
from $\log k$ adds nothing by itself, since two classes with the same
curve leave no room. We measure this room as the headroom $H$, the most
that an oracle valuing units by true accuracy attains above $1/k$ at any
spend, on 50:50 mixes at equal unit cost (\Cref{sec:app-headroom}). We
relate it to $L = \max(T, \Gamma)$. Here $T = w_A w_B \max_j |m_A(j) - m_B(j)|$
is the largest cross-class marginal-gain gap at one rank (for class shares $w$
and marginal gains $m$), and $\Gamma$ is the largest gain from non-concavity
within a class. In every case we tested, $H \ge L$, and on synthetic curves,
$H/L$ is 1 to 2.0 (\Cref{fig:headroom}). There, $H$ reaches about 2 points
only with a gap of about 8 points in the second unit's gain, a nearly flat
class, or a stepped curve. On the 18 program pairs of P1 to P3, $H$ is 0.2
to 1.0 points, and on difficulty mixes of P1 with REBASE, cross-fitted, it
is 0.4 to 1.9 points. These are mixes where $1/k$ suffices. On P6,
PutnamBench is nearly flat, and $H$ reaches 2.2 points (90\% interval 1.6 to
2.9), or 2.9 points (2.1 to 3.6) at the real time per attempt.

\input{figures/06_lean}

\noindent\textbf{Theorem proving.}\, With an exact verifier, a request
stops at its first verified proof, so an easy request ends early and leaves
the rest of its budget unused. The units that $1/k$ spends in vain then
come only from requests that cannot be solved, a flat class in the terms
above. Real traffic mixes in problems the policy cannot solve, and the
server cannot tell them apart on arrival. The Lean mix of \Cref{fig:lean}
has such a class. At this budget, PutnamBench's SLO attainment is 0\% to
0.8\%. As its headroom predicts, $1/k$ values the units of both classes
alike and spends 59\% of its attempts on PutnamBench at 306\,req/h, while
the measured curve spends 10\%. The curve learns from calibration runs
alone, without reference proofs, that this class gains almost nothing per
attempt. The moved attempts raise miniF2F's SLO attainment from 61.2\% to
68.0\%. Over all requests, the measured curve attains 3.2 points more than
$1/k$ at 306\,req/h (95\% interval 2.2 to 4.3), close to that headroom.
The gap grows with the load, from 1.3 points at 153\,req/h (0.1 to 2.5) to
4.1 points at 613\,req/h (2.5 to 5.7). Under a fixed load, the curve
amounts to a fixed budget per class, so a static budget per class tuned
for that load can keep pace with it. Ours, selected once on the calibration
theorems for 153\,req/h, differs from the curve there by $-0.1$ points
($-1.3$ to $+1.1$). As the load rises, this static policy falls behind by
1.4 points at 306\,req/h (0.5 to 2.4) and 6.6 points at 613\,req/h (4.9 to
8.4). At 613\,req/h, it attains 26.6\% against 29.1\% on $1/k$. The curve needs no tuning per
load, and $\lambda$ adapts it as the load changes. $1/k$ thus stays the
default, and a measured curve gains where a class's curve departs this far
from it.

\noindent\textbf{Overhead.}\, We time the work of \sys on P1 with
REBASE, without speculation, which runs off the critical path. Per
step, it takes 0.15\% of the median step time at 6\,req/s and 0.37\% at
1\,req/s (\Cref{tab:overhead}).

\subsection{Limitations}
\label{sec:eval-limits}

\sys gains least on programs that can answer at any time, such as
MCTS, and under deadlines as short as half the full budget's unloaded
P90 latency (\Cref{sec:eval-load}). The cut ignores how much time a
request has left (\Cref{sec:design-spec}). Each pair runs one engine replica, and we have not tested
several replicas behind one threshold. vLLM does not preempt by
priority, so a unit of low value runs to its end once it starts.
Arrivals are Poisson apart from the time-varying profiles, and five of
our six pairs solve math problems.

%% file: tables/06_pairs.tex
\begin{table}[t]
  \centering
  \begin{minipage}{\columnwidth}
  \centering
  \scriptsize
  \caption{Policy--judge pairs and the deadline $D$ of each program at $\kappa = 2$ (R: REBASE, B: beam search, M: MCTS, N: Best-of-$N$). $T_{\mathrm{ref}}$ is the P90 latency at the high budget, one request at a time. Qwen3-8B runs in thinking mode. DS: DeepSeek.}
  \label{tab:pairs}
  \setlength{\tabcolsep}{1.2pt}
  \begin{tabular*}{\linewidth}{@{\extracolsep{\fill}}llllrrrr@{}}
    \toprule
    & & & & \multicolumn{4}{c}{$D$ (s)} \\
    \cmidrule(l){5-8}
    & Policy & Judge & Dataset & R & B & M & N \\
    \midrule
    P1 & Llemma-7B & Llemma-34B RM & MATH-500 & 28 & 27 & 70 & 15 \\
    P2 & Llemma-34B & Llemma-34B RM & MATH-500 & 54 & 44 & 137 & 30 \\
    P3 & Qwen2.5-Math-7B & Qwen2.5-Math-PRM & OlympiadBench & 133 & 177 & 208 & 28 \\
    P4 & Qwen2.5-Coder-7B & self-confidence & LiveCodeBench & 47 & -- & -- & -- \\
    P5 & Qwen3-8B & self-confidence & OlympiadBench & -- & -- & -- & 446 \\
    P6 & DS-Prover-V2-7B & Lean verifier & miniF2F+Putnam & -- & -- & -- & 430 \\
    \bottomrule
  \end{tabular*}
  \end{minipage}
\end{table}

%% file: figures/06_e2e-rate.tex
\begin{figure*}[t]
  \centering
  \includegraphics[width=\textwidth]{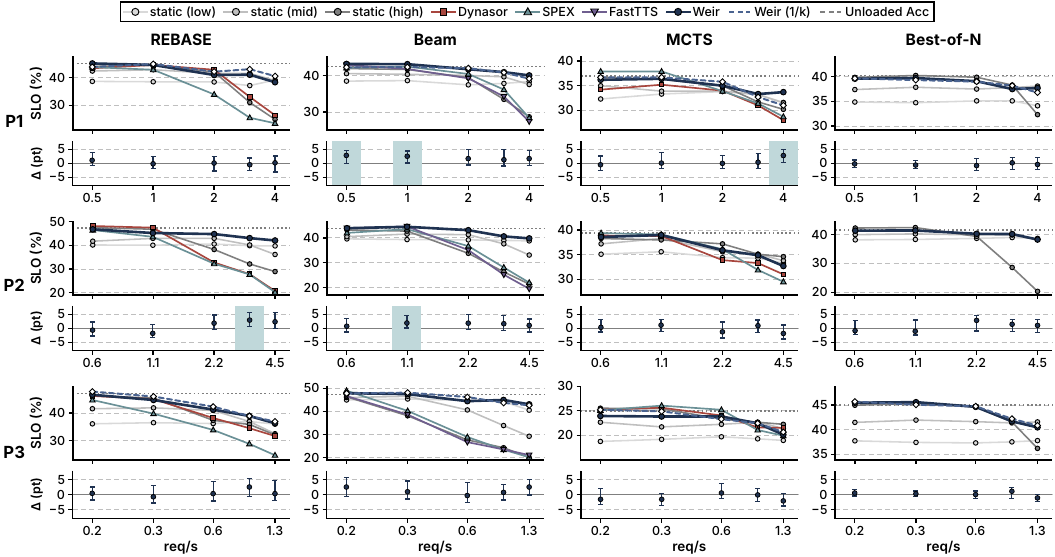}
  \vspace{-1.5em}
  \caption{SLO attainment against the request rate at $\kappa = 2$. Best-of-$N$ on P3 runs on four
streams at every load (\Cref{sec:app-trail}). Dotted: the program's unloaded accuracy (P3 Best-of-$N$: a separate 128-chain record). \sys on P1 and P3 also runs on $1/k$ (dashed). Strips: \sys minus the best static setting, in points with 95\% intervals (shaded: blue above zero, red below).}
  \label{fig:e2e-rate}
  \vspace{-1em}
\end{figure*}

%% file: figures/06_e2e-kappa.tex
\begin{figure}[t]
  \centering
  \includegraphics[width=\columnwidth]{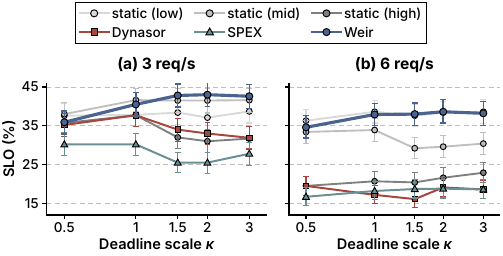}
  \caption{SLO attainment against $\kappa$ at (a) 3 and (b) 6\,req/s (P1, REBASE, \sys on $1/k$).}
  \label{fig:e2e-kappa}
\end{figure}

%% file: figures/06_timevary-both.tex
\begin{figure}[t]
  \centering
  \includegraphics[width=\columnwidth]{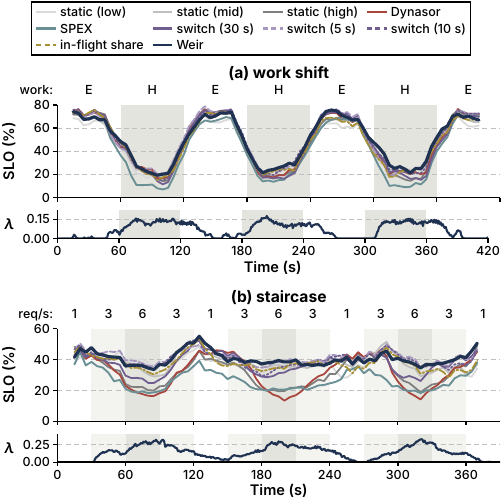}
  \caption{Time-varying load on P1 with REBASE. (a) A fixed 2\,req/s whose work per request changes every 60\,s, between easy (E, Levels 1 and 2) and hard (H, Levels 4 and 5) MATH problems outside MATH-500; (b) a staircase among 1, 3, and 6\,req/s, with the rate above each phase. Top, SLO attainment over a 30\,s arrival window; bottom, the threshold $\lambda$ of \sys on $1/k$. Load switches pick the budget at arrival from the rate over the last 30, 5, or 10\,s, and the in-flight share from the requests in flight (\Cref{sec:app-baselines}).}
  \label{fig:timevary}
\end{figure}

%% file: figures/06_mix-both.tex
\begin{figure}[t]
  \centering
  \includegraphics[width=\columnwidth]{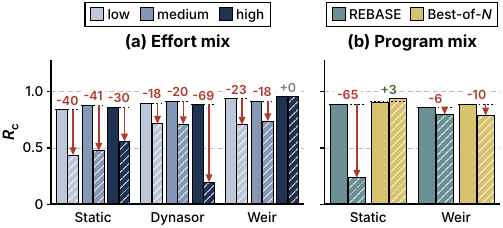}
  \caption{Retention $R_c$, attainment over unloaded accuracy, on P1 at 4 (plain) and 10\,req/s (hatched); numbers, change in points. (a) Three efforts in equal shares. Static, a static budget per effort. (b) REBASE and Best-of-$N$ on eight streams, with retention on two of them. Static, a static budget per program.}
  \label{fig:mix}
  \label{fig:mix-effort}
  \label{fig:mix-program}
  \vspace{-1em}
\end{figure}

%% file: figures/06_general.tex
\begin{figure}[t]
  \centering
  \includegraphics[width=\columnwidth]{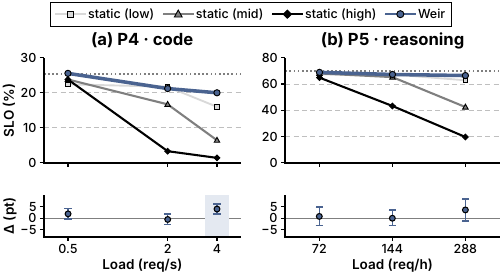}
  \caption{SLO attainment without a PRM, serving \sys on $1/k$ against static budgets (low, mid, high = 4, 8, 16 units). (a) P4: code generation (LiveCodeBench, REBASE). (b) P5: reasoning model in thinking mode (OlympiadBench, Best-of-$N$, $n = 250$). Top: SLO attainment against load (dotted: unloaded accuracy). Bottom: \sys minus the best static setting, in points with 95\% intervals (shaded: above zero).}
  \label{fig:general}
  \vspace{-1em}
\end{figure}

%% file: figures/06_cut-priority.tex
\begin{figure}[t]
  \centering
  \includegraphics[width=\columnwidth]{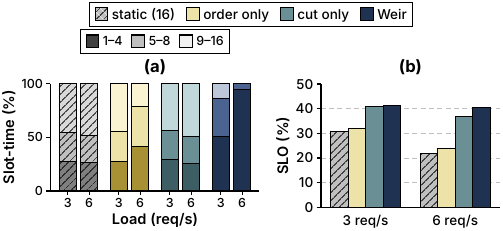}
  \caption{Cut and order (P1, REBASE, budget 16, one run each, 30--75\,s, on $1/k$). Order only: value order and engine priority, no cut. Cut only: random order, no priority. (a) Slot-time by rank; (b) SLO attainment.}
  \label{fig:cut-priority}
  \vspace{-1em}
\end{figure}

%% file: figures/06_lean.tex
\begin{figure}[t]
  \centering
  \includegraphics[width=\columnwidth]{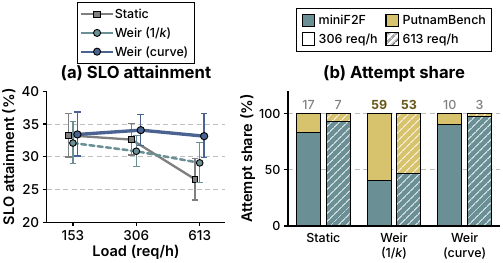}
  \caption{Theorem proving on P6, miniF2F and PutnamBench in equal shares. (a) SLO attainment over all requests from 153 to 613\,req/h (95\% intervals). (b) Share of proof attempts by class at 306 (plain) and 613\,req/h (hatched); numbers above bars show the PutnamBench share. Static: 16 attempts on miniF2F and 2 on PutnamBench, picked once on calibration theorems for 153\,req/h.}
  \label{fig:lean}
\end{figure}

%% file: sections/07related.tex
\section{Related Work}
\label{sec:related}

\noindent\textbf{LLM serving.}\,
LLM serving engines batch requests at the granularity of an
iteration~\cite{yu2022orca}, page the KV cache~\cite{kwon2023vllm}, and
share prefixes across the calls of one program~\cite{zheng2024sglang}.
SLO-oriented systems meet per-token SLOs on TTFT and TPOT by splitting
prefill from decoding~\cite{zhong2024distserve,patel2024splitwise} or
chunking prefills~\cite{agrawal2024sarathi}. Systems that trade
accuracy for latency choose a model variant~\cite{romero2021infaas,ahmad2024proteus},
an early exit~\cite{dai2024apparate}, or quantized
layers~\cite{su2026morphserve}, but measure accuracy offline as an
average, apart from the latency SLO. None holds each request to an SLO that requires
its answer to be both correct and on time (\Cref{sec:motiv-objective}).

\noindent\textbf{Serving test-time scaling.}\,
Dynasor stops a request's search once its intermediate answers agree and
schedules its calls as a gang~\cite{fu2025dynasor}. SPEX expands the
children of scored nodes while their siblings decode~\cite{zhong2026spex},
FastTTS extends beams speculatively when no other work waits, on an
edge GPU~\cite{chen2026fasttts}, and SpecScale prunes and deduplicates
speculative paths~\cite{jeong2026specscale}. Other methods cut a search
by partial judge scores~\cite{sun2024specrejection,cheshmi2025earlyrejection},
the model's own estimate~\cite{manvi2024adaptive}, or KV-cache
cost~\cite{hooper2025ets}, or give each query a budget from a learned
estimate of its gain~\cite{damani2025hardthink}. These works decide per
request and keep the budget as the load grows. \sys instead cuts all
searches with the load.

%% file: sections/08conclusion.tex
\section{Conclusion}
\label{sec:conclusion}

\sys serves test-time search under a quality-aware SLO by cutting each
search, unit by unit across requests, to what the load affords. It needs
no offline profiling or labeled data to adapt to the load. \sys reaches
up to twice the SLO attainment of existing systems under load. Under
time-varying load, it attains 1.7 points more than the best fixed budget
in hindsight when the rate changes (95\% interval 0.0 to 3.3) and 2.2
points more when the work changes (0.6 to 3.7). The runtime
needs only each program's order of its units, and fidelity bounds what
load can cost, on answer distributions that \sys estimates without
labels.

%% file: sections/10ai_disclosure.tex
\section*{AI Usage Disclosure}
We used Claude (Anthropic) and ChatGPT (OpenAI) throughout this work. They helped write and debug the serving and experiment code, write scripts that extract figure data and plot figures, and run and summarize experiments under the authors’ direction. They also drafted and revised paper text and helped draft the proofs in the appendix. The authors designed the system and the experiments, verified every number against the experiment logs, and reviewed and took full responsibility for all content.

%% file: sections/09appendix.tex
\appendix
\section{\sys Details}
\label{sec:app-runtime}
\label{sec:eval-ablation}

\input{tables/04_notation}

\subsection{Fidelity in Detail}
\label{sec:app-fidelity}

\paragraph{Finite runs.} The noise floor $\mathrm{fid}_0$ falls short
of 1 only because each set of runs is finite. Measured fidelity thus falls short of the true value by about
$1 - \mathrm{fid}_0$, its shortfall without a cut, and \sys estimates
the fidelity a cut gives up by $\Delta\mathrm{fid}$
(\Cref{eq:fid-gap}). This is an approximation, as the shortfall depends
on the shape of each answer distribution.

\paragraph{Constant shifts.} The objective of \Cref{eq:objective}
reads only the marginals $g$, so shifting $F_r$ by a constant per program does not
change the cut.

\paragraph{One step at a time.} $F(b)$ is measured on whole searches
at a fixed budget, yet \sys reads the same $g$ at every step. This
assumes that what a unit adds depends on its rank and not on the step
it runs in. The served points of \sys in
\Cref{fig:fidelity-accuracy}(b), cut step by step, stay within their
fidelity gap, which supports this reading indirectly. A measured curve
can also flatten to zero at its tail. Its tied ranks are then kept or
dropped together, and the kept units of each request still form a
prefix of its order (Proposition~1). \Cref{sec:app-value-theory} states
where the assumptions fail and bounds the loss when gains do not
diminish.

\subsection{Marginal Fidelity by Rank}
\label{sec:app-marginal}

\Cref{fig:marginal-fidelity} shows $m(k)$ for the four programs on P1.
It falls with rank at a rate set by the program: for REBASE and beam
search, a unit beyond the eighth adds under 2\% of what the first adds.

\input{figures/09_marginal-fidelity}

\subsection{Measured Curve}
\label{sec:app-curve}

\sys runs the program without load at budgets
$b_1 < \dots < b_n = B_{\max}$, spaced geometrically, and measures the
fidelity curve $F(b)$ (\Cref{eq:fidelity}) at each. It then makes $F$
non-decreasing and concave. Each rank in $(b_{i-1}, b_i]$ receives the
average rise of $F$ over that interval,
\begin{equation}
  \bar{m}_i \;=\; \frac{F(b_i) - F(b_{i-1})}{b_i - b_{i-1}},
  \qquad b_{i-1} < k \le b_i,
  \label{eq:unit-value}
\end{equation}
with $b_0 = 0$ and $F(0) = 0$. A rank's value is thus the fidelity that
one unit adds within its interval. \sys smooths these averages so that
$m(k)$ never rises with rank, and reads $m(k)$ from a table at run time
(\Cref{sec:app-curve-smooth}). It keeps their absolute size, so that
programs can be compared on one scale. The measured curve is thus an
estimate of $g$ from a finite number of runs.
\Cref{sec:app-impl} gives the runs per budget, and
\Cref{sec:app-offline-cost} their cost. \sys can also learn the curve
while serving, starting from $1/k$ (\Cref{sec:app-online}).

\subsection{Smooth Curve}
\label{sec:app-curve-smooth}

\sys interpolates $m(k)$ inside each interval $(b_{i-1}, b_i]$ from
the averages $\bar{m}_i$ of \Cref{eq:unit-value}, where $F$ is the
curve after it is made non-decreasing and concave; for Best-of-$N$ on
P1, this sets $F(16)$ to $F(8)$. Adjacent intervals that this leaves at
the same level are first merged into one. An interval of one
rank keeps its average, and an interval with zero average stays zero.
Otherwise, the values fall geometrically from
$\sqrt{\bar{m}_{i-1}\bar{m}_i}$ to $\sqrt{\bar{m}_i\bar{m}_{i+1}}$,
read at the center of each rank, and are then scaled so that their sum
equals $(b_i - b_{i-1})\,\bar{m}_i$. The curve thus passes through $F$
at every budget that remains after merging. The last interval, and an interval followed by one
of zero value, end at $\bar{m}_i\sqrt{\bar{m}_i/\bar{m}_{i-1}}$ instead,
which continues the ratio of the half step before. A first interval
longer than one rank, as for MCTS, starts at
$\bar{m}_1\sqrt{\bar{m}_1/\bar{m}_2}$ in the same way. Where an interval would end at or below the first value of
the next, \sys replaces it with the geometric run of the same total
that ends just above that value, working from the last interval back.
The values thus fall strictly inside each interval and never rise from
one interval to the next.

A simpler, stepped form gives every rank of an interval its average
$\bar{m}_i$. Apart from \sys on P1 to P3 in \Cref{fig:e2e-rate} and the
comparisons with $1/k$ (\Cref{fig:curve-inv,fig:curve-inv-blocks}), the
experiments, including P4, use the stepped form, and P6 uses each
rank's measured gain. On the seven
blocks checked, the smooth curve changes attainment by at most 2.8
points and mean latency by $-5.2$ to $+4.1$\,s.

\subsection{Threshold and Issuing}

\paragraph{Threshold.}
\label{sec:app-threshold}
The threshold is the value of the $C$-th most valuable unit among those
proposed, queued, and running (\Cref{eq:threshold}). A unit runs to its
end once it enters, so \sys smooths the threshold over about one step's
latency, and a brief dip keeps no unit of low value:
\begin{equation}
  \lambda \;\leftarrow\; \lambda + \bigl(1 - e^{-\Delta t/\tau}\bigr)
  \bigl(\hat{\lambda} - \lambda\bigr),
  \label{eq:threshold-smooth}
\end{equation}
where $\Delta t$ is the time since the last update and $\tau$ the recent
latency of one step. Units already running or queued set the threshold
but are not tested against it.

\paragraph{Zero threshold.} Running each request at its full budget on an
idle engine, and speculating there, requires the threshold to reach zero.
After a busy period, a smoothed threshold approaches zero but never
reaches it, and a program whose curve flattens at its top, such as
Best-of-$N$ beyond eight chains, has units of zero value that need exactly
zero. \sys treats a threshold below $10^{-3}$, under every positive unit
value, as zero, so an idle engine runs each request in full and
speculates again.

\paragraph{Deadline check.} The deadline check of
\Cref{sec:design-threshold} requires the time a unit will take. That time
changes with load, so \sys estimates it from the recent latency of one
step. A request issues no step that cannot finish before $D$, and at $D$
it returns the answer of its finished solutions. A request with no unit
above the threshold waits one step before checking its units again.

\paragraph{Queue.} Issued units wait in a client queue ordered by value
alone, with no reordering by deadline, and are sent while fewer than $C$
run, with their value as the engine priority. Within a step, a unit still
waiting when its siblings have finished is dropped, so that the step does
not wait on it. A request issues its units in rank order, and the queue
orders them by value, so the units still waiting are the request's
lowest-ranked kept ones. The units that ran thus still form a prefix
(Proposition~1).

\paragraph{Nested order.}
\label{sec:app-nested}
The threshold keeps a prefix of each step's units, so the plan must be in
nested order: every $K$-prefix equals the program's own allocation at
budget $K$. A program that adds units one at a time, as Best-of-$N$ adds
chains and MCTS adds rollouts, issues them in this order. A program that
splits a step's budget among candidates in general does not. REBASE, for
instance, splits a step's units among nodes by their scores and lists
them node by node; at budget 16, most of its first four listed units are
children of the top-scored node, so a prefix would collapse the search
onto one lineage. \sys lists such a plan in the order the program's own
split adds units as the budget grows from 1 to $B_{\max}$. When the
split never takes a unit away from a candidate as the budget grows, as
REBASE's does, every prefix is the program's own allocation at that
budget, and a cut keeps a smaller search of the same program with as
many units as before. The smaller budget is then reproduced exactly for
Best-of-$N$, REBASE, and MCTS, and for beam search at budgets up to or
multiples of $M = 4$, the number of children each kept beam expands.

\input{sections/09appendix_theory}

\subsection{Capacity Search}
\label{sec:design-capacity}

The engine starts whatever waits whenever it has room, so \sys sends
units only while fewer than $C$ run. The same $C$ bounds two counts:
the threshold's pool counts a unit until the judge scores it, while
admission to the engine counts only units that are generating. $C$ depends on the model,
the hardware, and the mix of requests, so \sys adjusts it while
serving with a simple hill-climb. It reads the engine's generation throughput over windows of four
step latencies, and only when the running set sits at $C$ in at least
80\% of samples. A gain beyond two standard errors repeats the step, a
loss reverses it, and no change steps down, so $C$ settles at the
smallest value that sustains the peak. Steps are $\max(8, C/8)$ units,
and $C$ stays in $[16, 256]$, starting at 128. Its effect is measured in \Cref{sec:app-capacity-eval}.

\subsection{Speculation}
\label{sec:app-spec}

Speculation requires children that the
program will keep. A program with step barriers, such as REBASE or beam
search, leaves slots idle while a step waits for its slowest unit, and
only the children its next selection keeps turn that idle time into
progress. As in SPEX~\cite{zhong2026spex}, \sys runs speculative children
one at a time, and it issues those most likely to be kept: a child of
node $n$ is kept if the barrier gives $n$ at least as many children as
the child's rank, a probability that \sys estimates by sampling the
scores of $n$'s pending siblings from calibration runs. Best-of-$N$ has
no barrier. MCTS waits at each expansion, but the node it expands next
follows from its search statistics, not from a child's rank, so this
rule does not apply. On an idle engine, both run their full budget
without speculation. Speculative children are issued only at a zero threshold,
at a priority below every kept unit. Once the threshold rises, no new
ones are issued. Since vLLM does not preempt by priority, running ones
finish; the client cancels only those the barrier will surely discard.

\section{Implementation Details}
\label{sec:app-impl}
\label{sec:app-baselines}

\paragraph{Runs.} Calibration uses 8 unloaded runs at each budget,
compared against maximum-budget runs of other seeds: 1,
2, 4, 8, and 16 units for REBASE, beam search, and Best-of-$N$, and 5,
10, and 20 rollouts for MCTS (cost in \Cref{sec:app-offline-cost}). The
capacity $C$ starts at 128 and is searched in $[16, 256]$; only REBASE
and beam search speculate. For the deadline scale
(\Cref{fig:e2e-kappa}), the other systems run on one new P1 instance at
6\,req/s and on one server on different days at 3\,req/s; \sys ran
later on another instance. For cut and
order (\Cref{fig:cut-priority}), only \sys and the cut-only arm run as a
pair on one instance; the static and order-only arms ran on others.
For the cut-only arm, each unit's rank in the program's order is
recovered by replaying the per-request shuffle. \sys's run there differs from an
earlier run on another instance by $+1.4$ and $+0.8$ points at 3 and
6\,req/s, both 95\% intervals covering zero.
The deadline scale and the static and order-only arms of cut and order
are thus unpaired comparisons across instances, and differences of one
to two points among them are within this variation. Its queue samples poll the
engine's count of waiting requests every 0.25\,s, 30 to 75\,s into each
run. For time-varying load (\Cref{fig:timevary}), the ten systems of each
profile run back to back on one instance. On P1 in \Cref{fig:e2e-rate},
the two lines of \sys run together on one new instance, and pooled per
program, the measured curve stays within 0.8 points of its earlier
record ($-0.5$ on REBASE, $-0.1$ on Best-of-$N$, $+0.2$ on beam search,
and $+0.8$ on MCTS). On P3, the $1/k$ line runs on an instance where the
measured curve, run again, stays within 0.8 points of its record per
program ($-0.3$ on REBASE, $+0.8$ on Best-of-$N$, $+0.6$ on beam search,
and $-0.3$ on MCTS). Four of its points ran on an earlier instance, REBASE
at 0.63 and 0.95\,req/s, beam search at 0.32\,req/s, and stream A of
Best-of-$N$ at 0.95\,req/s, and their differences from the curve lie in
the range of the others. Its Best-of-$N$ points at 0.63 and 1.27\,req/s
pool streams A and B, against A to D for the curve, and its REBASE
point at 0.16\,req/s ran on a third instance. The curve of P1 with
Best-of-$N$ predates the rule that a run without an answer never matches;
within one program only the order of values matters, so its units are
served alike. The calibration of P3 with Best-of-$N$ completes 171 of its
200 problems, which scales its curve but keeps the order of its values.

\ifoptiona
\paragraph{Program API.}
\label{sec:app-api}
A program declares its maximum budget and implements three calls, and
\sys serves each request in a loop of steps until the request stops:
\begin{lstlisting}[aboveskip=3pt, belowskip=3pt]
class Program:                       # by the program
    B_max: int                       # maximum budget
    def propose(self, req): ...      # ranked units
    def update(self, req, done): ... # finished units
    def answer(self, req): ...       # from finished

tts.calibrate(prog, unlabeled)       # optional
while not tts.stopped(req):          # until deadline
    units = filter(tts.keep, prog.propose(req))
    prog.update(req, await tts.run(req, units))
return prog.answer(req)
\end{lstlisting}
After an optional calibration (line~7), each step keeps the proposed
units above the threshold and runs them (lines~8--10), and the program
then answers (line~11).
\fi

\ifoptiona
\paragraph{Overhead.}
\label{sec:app-overhead}
\Cref{tab:overhead} breaks the work of \sys down by operation on P1
with REBASE, without speculation: the P50 per call at 6\,req/s and the
mean cost per step as a share of the median step time.

\input{tables/06_overhead}
\fi

\paragraph{Search programs.}
\label{sec:app-programs}
We reimplement REBASE from its authors' code
(\url{github.com/thu-wyz/inference_scaling}), beam search from
search-and-learn (\url{github.com/huggingface/search-and-learn}), and
rStar-MCTS from the SPEX artifact (\url{github.com/PKU-SEC-Lab/SPEX}). A unit is a chain in Best-of-$N$ and a node
expansion in beam search and REBASE. Best-of-$N$ ranks chains in issue
order, and beam search and REBASE rank a step's units by their parents'
scores. MCTS ranks rollouts in the order they run, so \sys admits a whole
rollout at once. Near the deadline, \sys stops an MCTS search only when
one more expansion can no longer finish; leaves of a partial rollout
count toward the answer, as in the static settings. Attaching a program takes 29 to 93 lines of Python (MCTS
29, Best-of-$N$ 42, REBASE and beam search 71, plus 22 for REBASE's rank
order) over 336 shared lines.

\paragraph{Common stack.} Every baseline uses the same engines,
programs, and deadlines as \sys, and answers at the deadline from its
finished solutions.

\paragraph{Load switch.} The load switch picks a request's budget when it
arrives, from the arrival rate of the last 5, 10, or 30\,s. Its switching rates are
set in advance, with labels, from the best static budget per load on
stream A: width 16 below 2.5\,req/s, 8 below 5\,req/s, and 4 above.
This favours the load switch. The budget is fixed at admission. At
2\,req/s with shifting work (\Cref{fig:timevary}(a)), the 5\,s switch
gives about 71\% of easy and of hard requests width 16 and the rest
width 8.

\paragraph{In-flight share.} At admission, a request receives width
$\min(16, \max(1, 2^{\lfloor \log_2 (128/n) \rfloor}))$, where $n$ counts
the requests in flight, itself included. The width stays fixed for the
request's lifetime. On the staircase, \sys attains 2.5 points more (95\%
interval 1.0 to 4.0).

\paragraph{Dynasor.} Its serving code is not public, so we reimplemented
it from the paper. A request stops once its finished answers agree: at
0.75 agreement among eight answers for REBASE, and by the paper's
certaindex for MCTS, with its threshold calibrated on labeled problems.
Requests are scheduled as gangs in approximate shortest-job-first order,
and one that has waited $T_{\mathrm{ref}}$ goes first.

\paragraph{FastTTS.} We ported its scheduling rules; its memory split
between policy and judge does not apply, as our judge has its own GPU.
Beam search runs at the high budget. Speculation extends beams only while
no regular unit waits and stops at the step barrier. Candidates come from
its score bins, four per step, with per-node caps $M_i = W - j + 1$ for beam width $W$; as
no bin edges are published, we use per-step score quantiles.

\paragraph{SPEX.} We ported its artifact's budget coordinator, lookahead
with its usefulness gate, early termination, and minimum-score majority
vote, at our width of 16 instead of 8. Beam search, absent from the
artifact, follows the paper. The artifact serves a closed batch and
grants speculation from a pool of 1.5 times the batch size times the
width. Under open arrivals, the port sums the widths of the requests in
service, which matches the artifact when as many requests are in service
as its batch holds. Under overload, the pool grows with the backlog: at
2\,req/s a request receives 83 speculative children, 43 of them reused,
and as the main path waits for every child of a depth, it reaches depth
3.4 against 6.9 for the high budget. A pool capped at the engine's
capacity is a natural adaptation to open arrivals. We did not evaluate
it, and it would limit SPEX's speculation under overload.
At 0.5 and 1\,req/s, the light load SPEX targets, its attainment is
within 1.7 points of the high budget on REBASE and beam search, with
every interval overlapping; there a request receives 151 to 176
speculative children on REBASE, 61 to 64 of them reused.

\section{Additional Experiments}
\label{sec:app-experiments}

\subsection{Fidelity under Load}
\label{sec:eval-fidelity}

Across budgets, the rank correlation between fidelity and accuracy is
0.9 to 1.0 within each of the 13 calibrated workloads in
\Cref{fig:fidelity-accuracy}(a). Pooled over the 46 points below
$B_{\max}$ (each normalized by its workload's noise floor and $B_{\max}$
accuracy), the correlation is 0.90 (0.82 to 0.96, resampling workloads).
On raw values it is 0.74, because workloads differ in noise floor (0.28
to 0.73) and accuracy (0.20 to 0.50); across workloads at one or two
units, where accuracy still falls short, it is 0.76 to 0.79.
A cut can lose accuracy only on the answers it changes. Every request
returns by its deadline, and an unanswered request counts as incorrect.
Thus SLO attainment $A$ falls at most $1 - \mathrm{fid}$ below
$\mathrm{Acc}^{*}_e$, the program's unloaded accuracy at effort $e$:
$A \ge \mathrm{Acc}^{*}_e - (1 - \mathrm{fid})$. In practice, the attainment lost stays within the fidelity gap
(\Cref{fig:fidelity-accuracy}(b)). Across 56 served workloads on P1
(static budgets and \sys, 0.5 to 10\,req/s), attainment loss exceeds
the gap only within its 95\% interval. The two follow the same order
(Spearman $\rho = 0.99$), driven largely by unanswered requests whose
share orders the loss nearly as well ($\rho = 0.87$). Among answered requests, load moves answers without a
matching loss of accuracy, such as between wrong answers, so points fall
below the line. The served fidelity and its floor use two runs per
problem; the curves are calibrated with eight.

\subsection{Latency and Answers per Load}
\label{sec:app-latency}

\Cref{fig:latency-all} shows the P50 latency of every system and
static setting in \Cref{fig:e2e-rate}. Although \sys does not target
latency directly, it returns sooner under load. At the highest load on
REBASE and beam search, Dynasor, SPEX, and FastTTS reach the deadline,
whereas \sys returns in 8 to 10\,s on P1 and P2 (at most a third of the
deadline). Only at light load on beam search is SPEX faster, 3.6\,s against
6.0\,s on P1. On P2 with Best-of-$N$ at
2.23\,req/s, the threshold is still low, so \sys issues 15.5 chains per
request, close to the full width. Two thirds of the requests then return
at the deadline with the chains finished by then. Attainment does not suffer,
and from 3.34\,req/s the threshold cuts the budget and the median return
drops to 19\,s. With MCTS, from twice the reference load on, the P50
of \sys and of the high static budget is within 7\,s of the deadline.
The low static budget returns sooner, at 22 and 57\,s on P1 at 3 and
4\,req/s.

\input{figures/09_latency-all}

\subsection{Best-of-$N$ on P3 on Four Streams}
\label{sec:app-trail}
Best-of-$N$ on P3 runs on four streams (A to D) at every load; streams
C and D (seeds 2 and 3) use the same problems and settings as A and B.
On A and B alone in the main grid, \sys falls below the best static
setting at 0.63 and 1.27\,req/s by 2.2 and 2.3 points (\Cref{tab:trail}).
Selecting the static setting on three streams and scoring on the fourth
(\Cref{fig:e2e-rate}), the gap across 0.16, 0.32, 0.63, 0.95, and
1.27\,req/s is $+0.5$ ($-0.5$ to $+1.6$), $+0.3$ ($-0.7$ to $+1.2$),
0.0 ($-1.2$ to $+1.2$), $+1.1$ ($-1.3$ to $+2.5$), and $-1.1$ ($-2.3$
to $+0.1$) points, with every 95\% interval covering zero. The static
budget of 4 chains is never best (37.3\% to 37.8\%). At 0.63 and
1.27\,req/s, streams A--B and C--D run on two server instances (all arms
of a stream sharing one instance). Against the main-grid static budgets
(16 chains at 0.63\,req/s, 8 at 1.27\,req/s), \sys differs by 0.0 and
$-0.6$ points on A--B, and by 0.0 and $-1.6$ on C--D.

\input{tables/09_trail}

\subsection{The Curve against $1/k$ across Programs}
\label{sec:app-curve-inv}

\Cref{fig:curve-inv-blocks} compares the measured curve with $1/k$ on
ten blocks of programs and loads: REBASE on P3 at five loads, beam
search on P1 at 6\,req/s, and Best-of-$N$ on P1 at four loads. Every
block's 95\% interval covers zero, and pooled over the ten blocks, the
difference is $-0.45$ points ($-1.05$ to $+0.15$); mean latency
differs by $+0.03$\,s ($-0.29$ to $+0.34$). On Best-of-$N$ at 4 to
10\,req/s, the curve generates 2\% to 7\% fewer tokens than $1/k$
(\Cref{fig:curve-inv}), and 1.1\% (0.6 to 1.7) in a rerun of the cell
at 1 to 8\,req/s. \ifoptiona Under overload (Best-of-$N$ on P1, 12 to 24\,req/s, four
streams), the curve's peak goodput matches $1/k$ ($+0.067$\,req/s,
$-0.079$ to $+0.208$) while generating tokens at a 2\% to 5\% lower
rate. Goodput still rises at 24\,req/s, so neither reaches capacity in
this range.\fi Across programs, the curve's attainment differs from
$1/k$ by at most 1.8 points in any block, and neither is consistently
faster.

\paragraph{Per-request step cost.} Requests of one program differ in
step time. Dividing each request's values by its own measured step time
(an option outside the evaluated design) changes attainment by $-0.43$
to $+0.21$ points on REBASE (P1 at 8 and 10\,req/s; P3 at 1.27 and
2.54\,req/s), with every interval within $\pm1.5$. It lowers mean
latency by about 0.5\,s on P1 and 4.9 to 8.8\,s on P3 for both the
measured curve and $1/k$.

\input{figures/09_curve-inv-blocks}

\paragraph{Headroom.}
\label{sec:app-headroom}
\Cref{fig:headroom} plots the headroom of \Cref{sec:eval-curve} against $L$.
The oracle sweeps a threshold on each rank's true marginal accuracy. Every
request keeps its floor, equal values enter together, and accuracy is
interpolated between measured budgets. $H$ is the largest gap over spend,
usually at low spend, and at typical loads the gap is smaller. Difficulty
mixes combine MATH levels and GSM8K~\cite{cobbe2021verifiers}, some with
only 17 to 54 problems per class. Cross-fitting over halves of the problems
lowers their $H$ from 0.7 to 1.9 points in sample to 0.4 to 1.9 points.
Program pairs use cell means, without intervals, and those with MCTS compare
different unit types. Splitting the miniF2F theorems of P6 by source, mathd
problems against competition problems from AMC, AIME, and IMO, gives two
classes whose second attempt adds 5.4 and 6.0 points. On a 50:50 mix of the
two, $H$ is 0.2 points in sample and 0.0 cross-fitted.

\input{figures/09_headroom}
\ifoptiona\input{figures/06_curve-inv}\fi

\subsection{Mixed Traffic in Detail}
\label{sec:app-mix-class}

\Cref{tab:mix-retention} gives the retention of each class, with 95\%
intervals, behind \Cref{fig:mix}. On the effort mix at 10\,req/s, high
effort retains 96\% under \sys, and low and medium effort 71\% and 74\%.
Dynasor's high effort, at 20\%, falls below every other class of every
system. On the program mix on P1 at 10\,req/s, a static budget per
program keeps 94\% for Best-of-$N$ but 24\% for REBASE, and \sys keeps
79\% and 80\%. At 4\,req/s, the static budgets keep 91\% and 89\%, and
\sys keeps 89\% and 86\%. Over both rates and eight streams, \sys
attains 35.4\% against 31.3\%, 4.1 points more (95\% interval 3.2 to
5.0).

The table also lists rows omitted from the main text. On the P3 effort
mix, \sys attains 29.9\% at 1.9\,req/s and 26.9\% at 2.54\,req/s,
against 27.7\% and 26.1\% for a static budget per class. The gains are
$+2.1$ points ($-0.3$ to $+4.6$) and $+0.8$ points ($-1.7$ to $+3.6$).
At 2.54\,req/s, low, medium, and high effort retain 58\%, 64\%, and
71\%, against 54\%, 66\%, and 68\%.

\input{tables/09_mix-retention}
\ifoptiona
\paragraph{Measured curve against $1/k$ in mixes.} Against $1/k$,
measured curves change attainment by $+0.24$ points on P3 at 1.27 and
2.54\,req/s ($-0.71$ to $+1.13$) and by $+0.65$ on P1 at 10\,req/s
($-0.9$ to $+2.1$). Without the engine-time factor, across six mixes of
two or three programs on P1 to P3, they differ from $1/k$ by $-0.88$ to
$+0.47$ points (every 90\% interval within a pre-set 2.9-point margin).
One two-stream replication of the REBASE and Best-of-$N$ mix on P1 shows
$-2.1$ points ($-3.6$ to $-0.7$).
\fi

\subsection{Choice of the Effort Rule}
\label{sec:app-effort-rule}
\label{sec:app-effort-rules}
\sys values the units of a request at effort $e$ by the relative rank
(\Cref{eq:effort-value}). We compare it with two other rules. \emph{Scaling} divides the curve truncated at $B_e$ by
$F(B_e)$, so that every effort's values sum to one. \emph{Ignoring
effort} gives every request the same curve, $v_r(k) = m(k)$, and effort
only caps its units at $B_e$.

\Cref{fig:effort-rule} measures what the relative rank costs against
scaling and against ignoring effort, all on $1/k$. Against
scaling, we ran P1 with REBASE and the effort mix of
\Cref{sec:eval-request} from 6 to 10\,req/s. Under heavy
load, scaling inverts the order of efforts: from 6\,req/s on, scaling
gives low, medium, and high effort 1245, 1388, and 1140 tokens per
request, against 406, 1209, and 2350 under the relative rank.

On P1 (4, 6, 8, and 10\,req/s), overall attainment is 37.8\%, 35.3\%,
34.0\%, and 33.5\% under relative rank. Ignoring effort raises those
numbers to 39.8\%, 38.2\%, 36.6\%, and 34.0\%. On P3 (1.27 to
2.54\,req/s), ignoring effort raises overall attainment by 2.0 to 4.3
points but lowers high-effort retention under load. Relative rank thus
gives high effort more search, costing up to 2.9 points overall on P1
(95\% CI: 0.6 to 5.4 at 6\,req/s) and 4.3 points on P3 (2.0 to 6.9 at
1.27\,req/s).

\input{figures/09_effort-rule}

\subsection{Threshold and Capacity}
\label{sec:app-threshold-ablation}
\paragraph{Judge bottleneck.} \Cref{fig:judge-bottleneck} removes two parts of the threshold on P3,
where the judge, not the policy, limits throughput: at width 16, a beam search
request spends 116 to 151\,s waiting for and being judged, against 11 to
18\,s on the policy. When the threshold's pool counts only units on the
policy, not those waiting for the judge (\Cref{sec:design-capacity}), the
threshold never binds. Beam search then runs at width 16, and its
attainment falls by 10 to 23 points from 0.32\,req/s on. Without the
stop at the budget the load affords (\Cref{sec:design-threshold}),
REBASE trails \sys by 5.0 points at 1.27\,req/s (32.0\% against
36.9\%). Counting the judge's units lets the threshold
see the stage that limits throughput, and the stop passes on the
capacity a finished request no longer needs.

\input{figures/09_judge-bottleneck}

\paragraph{Capacity search.}
\label{sec:app-capacity-eval}
This experiment compares the runtime $C$ (\Cref{sec:design-capacity})
with $C$ fixed. On P1 and P3, the median runtime $C$ lies between 96 and
160 in 127 of 129 runs on $1/k$ (98\%). The other two, both on P1, sit at
162. P4 is the exception. Across its six $1/k$ runs, the median $C$ ranges
from 85 to 177, and three of them fall outside 96 to 160.
\Cref{fig:ablation} compares runtime $C$ on P4 with $C$ fixed at 128,
both on $1/k$. Pooled attainment differs by $-0.7$ points (95\% CI:
$-1.9$ to $+0.4$). Pooled P50 latency differs by $-0.2$\,s ($-1.1$ to
$+0.4$\,s), running 3.0\,s shorter at 1.98\,req/s and 1.2\,s longer at
3.95\,req/s. On P5, where long thinking chains saturate
the KV cache much earlier, runtime $C$ adapts down to 24--31 concurrent chains.

\input{figures/09_ablation}

\subsection{Speculation}
\label{sec:app-spec-eval}

With and without speculation on $1/k$, SLO attainment differs by $+0.5$
to $+1.0$ points at 0.5 and 1\,req/s, and both 95\% intervals cover zero
(\Cref{fig:spec}). It shortens the mean time to return by 2.1 to 2.2\,s,
since it runs only on capacity that no regular unit wants. Speculative
units are 69\% to 73\% of those launched at light load and fall to a few
percent once the threshold rises. SelectSPEC~\cite{chen2026fasttts}
instead picks speculative children by their scores. On P1 with REBASE,
the reuse estimator differs from it in attainment by $-0.5$ to $+0.9$
points (both intervals cover zero), and requests return 0.6 to 1.0\,s
sooner (\Cref{fig:spec-select}).

\input{figures/09_spec}
\input{figures/09_spec-select}

\subsection{Calibration Size and Cost}
\label{sec:app-offline-cost}
\label{sec:eval-offline-cost}

Across all 13 served workloads of P1 to P4, 8\% to 100\% of our
collected calibration (0.2 to 12 GPU-hours per program) reproduces the
full zero pattern in $\ge$95\% of 30 resamples
(\Cref{fig:calib-convergence}). Most workloads need at most 2.2
GPU-hours, whereas beam search on P3 needs 12. On each workload's own
instance, the collected data equals 0.1 to 8 hours of serving, and the
converged subset equals 0.08 to 6.1 hours (under 45 minutes for every
workload except P3 beam search). \Cref{tab:offline-cost} lists the cost
of calibrating each program.

\input{tables/09_offline-cost}

\input{figures/09_calib-convergence}

%% file: tables/04_notation.tex
\begin{table}[t]
  \centering
  \begin{minipage}{\columnwidth}
  \centering
  \scriptsize
  \caption{Notation.}
  \label{tab:notation}
  \setlength{\tabcolsep}{3pt}
  \begin{tabular*}{\linewidth}{@{\extracolsep{\fill}}lp{0.80\linewidth}@{}}
    \toprule
    Symbol & Meaning \\
    \midrule
    $k$ & Rank of a unit in its program's order, 1 runs first \\
    $b$, $B_{\max}$ & Budget, units a search runs per step; its maximum \\
    $e$, $B_e$ & Effort of a request; its budget ceiling \\
    $D$, $\kappa$, $T_{\mathrm{ref}}$ & Deadline $D = \kappa\,T_{\mathrm{ref}}$, with $T_{\mathrm{ref}}$ the unloaded P90 latency at $B_{\max}$ \\
    $\mathrm{Acc}^{*}_e$ & Unloaded accuracy of a program at effort $e$ \\
    $\mathrm{fid}$, $\mathrm{fid}_0$ & Fidelity of served answers to the program's own; its noise floor \\
    $\Delta\mathrm{fid}$ & Fidelity gap, $\mathrm{fid}_0 - \mathrm{fid}$ \\
    $F(b)$, $g(k)$ & Fidelity curve at budget $b$; marginal fidelity $F(k) - F(k-1)$ \\
    $m(k)$ & Value curve, $1/k$ by default or a measured curve \\
    $v_r(k)$ & Value of request $r$'s $k$-th unit at its effort \\
    $\lambda$, $C$ & Threshold; number of units the engine runs at peak throughput \\
    $R_c$ & Retention, a class's attainment over its unloaded accuracy \\
    \bottomrule
  \end{tabular*}
  \end{minipage}
\end{table}

%% file: figures/09_marginal-fidelity.tex
\begin{figure}[t]
  \centering
  \includegraphics[width=\columnwidth]{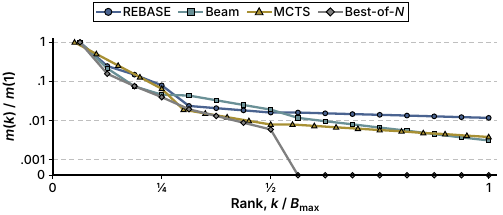}
  \caption{$m(k)/m(1)$ by rank as \sys serves it (P1; log scale above 0.001).}
  \label{fig:marginal-fidelity}
\end{figure}

%% file: sections/09appendix_theory.tex
\subsection{The Threshold Cut in a One-Step Model}
\label{sec:app-value-theory}

Consider one step with $n$ requests in flight. Request $r$ proposes
units ranked $k = 1, \dots, K_r$ in its program's order. Running its
first $b_r$ units gives it an expected fidelity $U_r(b_r)$, and its
$k$-th unit adds $g_r(k) = U_r(k) - U_r(k-1)$. The engine runs at most
$C$ units at a time. A threshold cut with values $v_r(k)$ keeps unit $k$
of request $r$ if $v_r(k)$ is at least the $C$-th largest value in
flight; ties go to the lower rank.

\paragraph{Assumptions.} The results rest on two assumptions.
\begin{itemize}[nosep,leftmargin=2.2em]
  \item[(A1)] \emph{Fidelity does not fall with budget}, $g_r(k) \ge 0$.
    Fidelity compares a search's answers with the program's own at
    $B_{\max}$, not with the correct answer. A larger budget thus moves
    the answers toward that reference even where accuracy itself falls
    with budget, as it can when a judge picks among more
    candidates~\cite{gao2023overoptimization}.
  \item[(A2)] \emph{Gains diminish}, so $g_r$ never rises with $k$.
    Accuracy grows sublinearly (\Cref{sec:motiv-accuracy}), and
    fidelity follows it.
\end{itemize}
Neither is guaranteed, so we check both on the 13 calibrated cells of
\Cref{fig:fidelity-accuracy}(a), 46 steps between consecutive measured
budgets. The rise of fidelity per unit never grows from one step to the
next, so A2 holds on every cell. Fidelity falls in two steps, both from
8 to 16 chains in Best-of-$N$, by 0.009 and 0.004, where it reaches the
noise floor. Each fall lies within sampling noise, as its 95\% interval
includes zero. Calibration projects every
measured curve onto a non-decreasing concave one
(\Cref{sec:design-value}), and the curves \sys serves meet both
assumptions.

\paragraph{Proposition 1 (prefix).} Assuming neither A1 nor A2, if
every $v_r$ never rises with $k$,
the cut keeps a prefix $\{1, \dots, b_r\}$ of each request, which a
nested order (\Cref{sec:app-nested}) makes the program's own plan at
that budget.

\emph{Proof.} If unit $k$ is kept and $j < k$, then $v_r(j) \ge v_r(k)$,
so unit $j$ is kept as well.

\paragraph{Proposition 2 (total fidelity).} Under A1 and A2, if
$v_r = g_r$ for every $r$,
the cut maximizes $\sum_r U_r(b_r)$ subject to $\sum_r b_r \le C$.

\emph{Proof.} Any allocation of prefixes earns
$\sum_r \sum_{k \le b_r} g_r(k)$, a sum of at most $C$ unit values, which
is at most the sum of the $C$ largest. The cut earns exactly that sum,
and by Proposition~1 its kept set is an allocation of prefixes. This is
the marginal allocation of \citet{fox1966marginal} for separable concave
objectives under one capacity constraint.

\paragraph{Proposition 3 (one class).} Under A1 and A2, if all $n$
requests share one
gain curve $g$ and one length $K$, as requests of one program and
effort do, then every value curve $m$ that falls strictly with rank,
$1/k$ included, gives each request $\lfloor C/n \rfloor$ or
$\lceil C/n \rceil$ units, and so maximizes total fidelity.

\emph{Proof.} With one strictly falling $m$ shared by all, the $C$
largest values are all rank-1 units, then all rank-2 units, and so on,
so the budgets differ by at most one. Taking $v = g$ in Proposition~2
gives the same round-robin order up to ties, among which every choice
earns the same total.

\paragraph{Proposition 4 (gains that do not diminish).} Under A1 alone,
let all $n$ requests share one curve $U$ of length $K$ with
$C \le nK$, and let $\hat{U}$ be the least concave majorant of $U$. Against
the best allocation, the round-robin allocation of Proposition~3 loses
at most
\[
  n\bigl(\hat{U}(C/n) - U(\lfloor C/n \rfloor)\bigr)
\]
of total fidelity. It is zero if $U$ is concave and $n$
divides $C$.

\emph{Proof.} Since $U$ does not fall, neither does $\hat{U}$, as a
concave majorant that fell after its peak could be capped at its value
at $K$ and stay a majorant. Any allocation with $\sum_r b_r \le C$ then
earns $\sum_r U(b_r) \le \sum_r \hat{U}(b_r) \le n\,\hat{U}(C/n)$, by
concavity and monotonicity of $\hat{U}$. Proposition~3 gives each
request $\lfloor C/n \rfloor$ or $\lceil C/n \rceil$ units, which earns
at least $n\,U(\lfloor C/n \rfloor)$ under A1.

\paragraph{Scope.} The model holds for one step. Requests in flight
sit at different depths, so their remaining gains differ even within
one class, and arrivals and departures change the pool between steps.
It ignores deadlines, which the runtime meets by keeping the engine's
queue short (\Cref{sec:design-spec}). The
gains are estimated on calibration problems, so the measured curve
maximizes the total only up to that estimate. The effort rule
(\Cref{sec:app-effort-rules}) departs from Proposition~2 on purpose,
giving high effort more search at a cost over all requests
(\Cref{sec:app-effort-rule}). Within one class, the values thus change
only what the model omits: while the threshold lags the load, or a unit
admitted earlier runs to its end, a curve that gives the later ranks
zero value keeps them out, and $1/k$ does not. Across programs,
units cost different engine time, a whole chain in Best-of-$N$ and one
step in REBASE. \sys divides each program's values by the engine time of
its units, so the threshold ranks units by gain per unit of engine time,
up to the estimate of that time.

%% file: tables/06_overhead.tex
\begin{table}[t]
  \centering
  \scriptsize
  \caption{Overhead of \sys (P1, REBASE, on $1/k$ at 6\,req/s): P50 per call at 6\,req/s, and mean cost per step as a share of the median step time.}
  \label{tab:overhead}
  \setlength{\tabcolsep}{5pt}
  \begin{tabular}{@{}llrr@{}}
    \toprule
    & & \multicolumn{2}{c}{\% step} \\
    \cmidrule(l){3-4}
    Function & Operations (P50 per call) & 6\,req/s & 1\,req/s \\
    \midrule
\csname @@input\endcsname tables/06_overhead_rows.tex
    \bottomrule
  \end{tabular}
\end{table}

%% file: figures/09_latency-all.tex
\begin{figure*}[t]
  \centering
  \includegraphics[width=\textwidth]{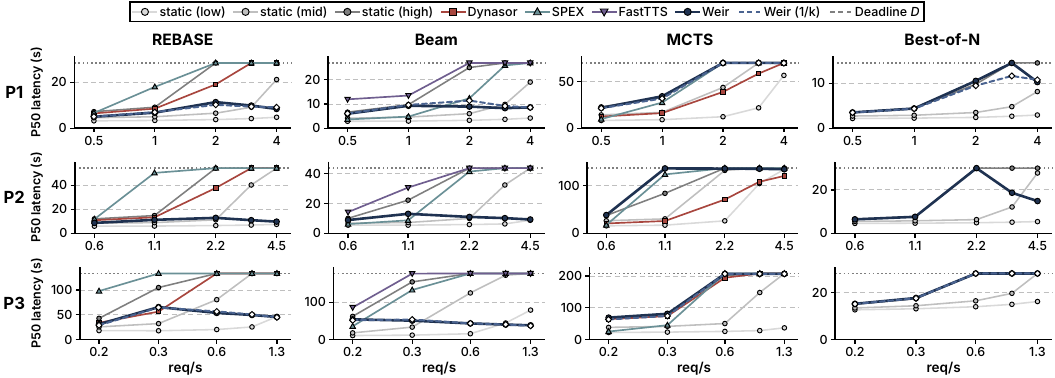}
  \caption{P50 latency of every system and setting of \Cref{fig:e2e-rate}. \sys on P1 and P3 also runs on $1/k$ (dashed). A request still searching at $D$ (dotted) counts as $D$.}
  \label{fig:latency-all}
\end{figure*}

%% file: tables/09_trail.tex
\begin{table}[t]
  \centering
  \scriptsize
  \caption{Best-of-$N$ on P3: \sys minus the static budget in points (95\% intervals). Row 1 shows the main grid; rows 2--4 show four-stream runs, with A--D selecting the static setting on three streams and scoring on the fourth.}
  \label{tab:trail}
  \setlength{\tabcolsep}{3pt}
  \begin{tabular}{@{}lcc@{}}
    \toprule
    Streams & 0.63\,req/s & 1.27\,req/s \\
    \midrule
\csname @@input\endcsname tables/09_trail_rows.tex
    \bottomrule
  \end{tabular}
\end{table}

%% file: figures/09_curve-inv-blocks.tex
\begin{figure}[t]
  \centering
  \includegraphics[width=\columnwidth]{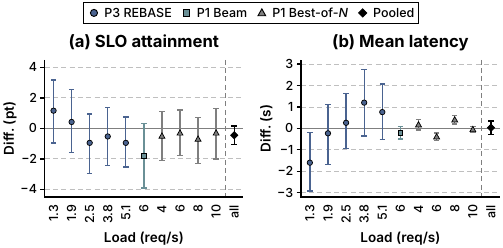}
  \caption{The measured curve minus $1/k$ per block, with 95\% intervals: (a) SLO attainment; (b) mean latency. Last point: pooled. Best-of-$N$ at 10\,req/s ran on another instance.}
  \label{fig:curve-inv-blocks}
\end{figure}

%% file: figures/09_headroom.tex
\begin{figure}[t]
  \centering
  \includegraphics[width=\columnwidth]{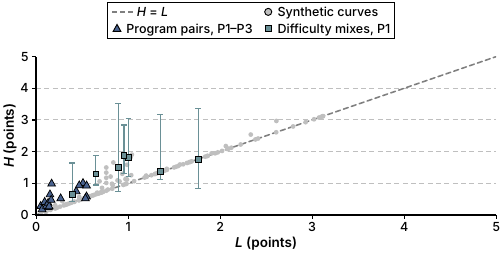}
  \caption{Headroom $H$ against $L$ on 50:50 mixes at equal unit cost, in sample (difficulty mixes: 90\% intervals). Gray, synthetic curves, some beyond the axes.}
  \label{fig:headroom}
\end{figure}

%% file: figures/06_curve-inv.tex
\begin{figure}[t]
  \centering
  \includegraphics[width=0.6\columnwidth]{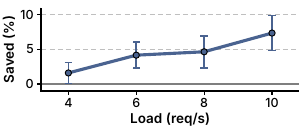}
  \caption{Generated tokens the measured curve saves against $1/k$ (Best-of-$N$, P1), in \% of $1/k$, with 95\% intervals. 10\,req/s ran on another instance.}
  \label{fig:curve-inv}
\end{figure}

%% file: tables/09_mix-retention.tex
\begin{table}[t]
  \centering
  \scriptsize
  \caption{Per-class retention $R_c$ (95\% intervals) on the REBASE effort mixes (P1, P3) and the P1 program mix (measured over two of its eight streams).}
  \label{tab:mix-retention}
  \setlength{\tabcolsep}{3pt}
  \begin{tabular}{@{}rlccc@{}}
    \toprule
    req/s & System & \multicolumn{3}{c}{Retention per class} \\
    \midrule
\csname @@input\endcsname tables/09_mix-retention_rows.tex
    \bottomrule
  \end{tabular}
\end{table}

%% file: figures/09_effort-rule.tex
\begin{figure}[t]
  \centering
  \includegraphics[width=\columnwidth]{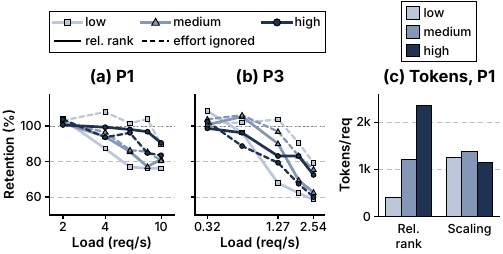}
  \caption{Effort rules on $1/k$. (a, b) Per-effort retention on P1 and P3 (dashed: effort ignored). (c) Tokens per effort at $\ge$6\,req/s on P1, comparing scaling against relative rank.}
  \label{fig:effort-rule}
\end{figure}

%% file: figures/09_judge-bottleneck.tex
\begin{figure}[t]
  \centering
  \includegraphics[width=\columnwidth]{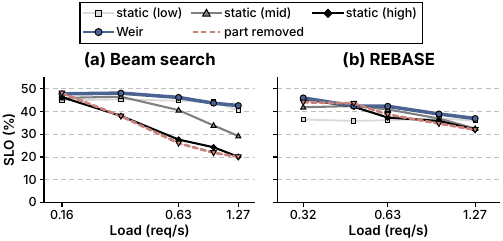}
  \caption{SLO attainment on P3 ($1/k$) with one part of \sys removed (dashed): (a) beam search, counting only units on the policy; (b) REBASE without the budget stop.}
  \label{fig:judge-bottleneck}
\end{figure}

%% file: figures/09_ablation.tex
\begin{figure}[t]
  \centering
  \includegraphics[width=\columnwidth]{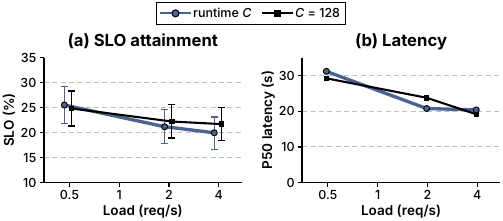}
  \caption{Runtime capacity $C$ against $C = 128$ on P4 with REBASE (both on $1/k$):
  (a) SLO attainment, with 95\% intervals; (b) P50 latency.}
  \label{fig:ablation}
\end{figure}

%% file: figures/09_spec.tex
\begin{figure}[t]
  \centering
  \includegraphics[width=\columnwidth]{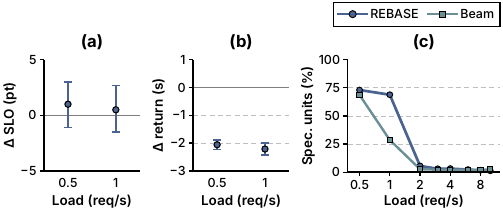}
  \caption{Speculation at a zero threshold (P1, on $1/k$): (a, b) REBASE with minus without, with 95\% intervals; (c) speculative share of launched units.}
  \label{fig:spec}
\end{figure}

%% file: figures/09_spec-select.tex
\begin{figure}[t]
  \centering
  \includegraphics[width=\columnwidth]{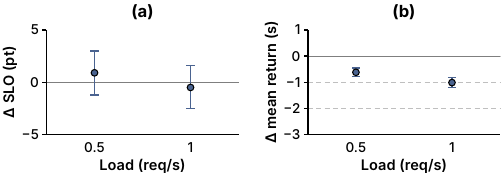}
  \caption{Reuse estimator minus SelectSPEC's score-based choice (P1, REBASE, on $1/k$; 95\% intervals).}
  \label{fig:spec-select}
\end{figure}

%% file: tables/09_offline-cost.tex
\begin{table}[t]
  \centering
  \footnotesize
  \caption{Calibration cost in GPU-hours: total collected, and the smallest subset (problems $\times$ runs per budget; Best-of-$N$: problems) reproducing the full zero pattern in $\ge$95\% of 30 resamples.}
  \label{tab:offline-cost}
  \setlength{\tabcolsep}{4pt}
  \begin{tabular}{@{}llrrrr@{}}
    \toprule
    Pair & Program & Collected & Converged at & GPU-h & Share \\
    \midrule
    P1 & REBASE & 3.1 & 50$\times$6 & 0.6 & 19\% \\
    P1 & Beam & 2.2 & 200$\times$4 & 1.1 & 50\% \\
    P1 & MCTS & 2.6 & 200$\times$6 & 1.9$^a$ & 75\% \\
    P1 & Best-of-$N$ & 0.2 & 150 & 0.2 & 75\% \\
    \midrule
    P2 & REBASE & 4.7 & 200$\times$2 & 1.2 & 25\% \\
    P2 & Beam & 4.4 & 200$\times$4 & 2.2 & 50\% \\
    P2 & MCTS & 5.3 & 100$\times$4 & 1.3 & 25\% \\
    P2 & Best-of-$N$ & 0.6 & 200 & 0.6 & 100\% \\
    \midrule
    P3 & REBASE & 9.6 & 25$\times$6 & 0.9 & 9\% \\
    P3 & Beam & 16.3 & 200$\times$6 & 12.2 & 75\% \\
    P3 & MCTS & 5.9 & 50$\times$8 & 1.5 & 25\% \\
    P3 & Best-of-$N$ & 0.7 & 50 & 0.2 & 29\% \\
    \midrule
    P4 & REBASE & 3.5 & 25$\times$4 & 0.3 & 8\% \\
    \midrule
    P6 & Best-of-$N$ & 8.8$^b$ & 250$^c$ & 8.8 & 100\% \\
    \bottomrule
  \end{tabular}
  \vspace{2pt}
  \parbox{\columnwidth}{\scriptsize
    $^a$Served from a $1-\mathrm{TV}$ curve (0.32\,GPU-h under the standard estimator).
    $^b$250 theorems $\times$ 32 proofs on one GPU; CPU Lean checks ($\le 8$ concurrent) add 22.5\,h wall time.
    $^c$PutnamBench's non-zero signal comes from one verified theorem, requiring all 250 theorems; miniF2F alone converges at 25.}
\end{table}

%% file: figures/09_calib-convergence.tex
\begin{figure}[t]
  \centering
  \includegraphics[width=\columnwidth]{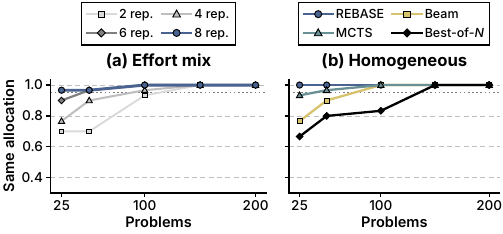}
  \caption{Share of 30 resampled calibrations that match the full calibration's allocation, by number of problems (REBASE): (a) efforts mixed; (b) one effort. Dotted: 0.95.}
  \label{fig:calib-convergence}
\end{figure}

%% file: sections/09appendix_online.tex
\subsection{Learning the Curve while Serving}
\label{sec:app-online}
\sys can learn a measured curve without an offline run. It starts from
$1/k$. While the engine is idle ($\lambda \approx 0$), it gathers
reference answers at the lowest priority and cancels them when load
arrives. It then refits the curve by the steps of
\Cref{sec:app-curve}, from agreement with one reference answer.

\input{figures/06_online-timeline}

We test this on three workloads. The estimate pools the last 50
requests, starts after 30, and is shrunk toward the starting curve with
weight $n/(n+10)$ on $n$ requests. For Best-of-$N$ on P1, idle requests
run 16 more chains as the reference, and \sys serves at 6 and
10\,req/s on four streams, 3,504 paired requests. Against $1/k$, the
learned curve generates 2.5\% fewer tokens (95\% interval 1.4 to 3.6),
and attainment differs by $+0.3$ points ($-0.6$ to $+1.1$), while
mean latency is 0.33\,s longer. The offline
curve saves 4.8\% (3.6 to 6.0), so learning online recovers about half
of it. The first update already moves the curve toward the measured
one, and later ones vary it only within sampling spread
(\Cref{fig:online}). The learned curve keeps a small value on chains 9
to 16, where the measured curve has none. Online, \sys scores a budget
by how often its answer matches one reference answer, which still rises
past eight chains, while the measured curve reaches its noise floor at
eight. With 50 problems in the window, the learned curve also varies
across streams.
For REBASE on P3 at 1.27\,req/s, shadow searches run only while the
engine is idle and are cancelled when load arrives (streams A and B,
681 paired requests). A run with the learned curve fixed differs from
the online run by $+0.27$\,s in mean latency ($-1.39$ to $+1.84$), and
against $1/k$, attainment differs by $-0.59$ points ($-3.09$ to
$+2.06$). All 39 updates occurred in idle periods, and only 0.1\% of
the shadow work fell under load. Last, on a MATH-500 and GSM8K mix on P1
with REBASE (3 to 5.5\,req/s, streams A and B, 3,000 paired requests),
GSM8K starts from the MATH curve and learns its own from shadow searches
in idle periods. Over all requests, it attains 1.1 points more than the
fixed MATH curve ($-0.2$ to $+2.4$).
On GSM8K, the class it targets, it gains 2.1 points (0.5 to 3.6),
against 2.4 for the curve measured on GSM8K itself, again at no
measurable latency cost. Online update thus recovers part of the
curve's saving on Best-of-$N$ and corrects most of a wrong curve for
the class whose curve it relearns.

%% file: figures/06_online-timeline.tex
\begin{figure}[t]
  \centering
  \includegraphics[width=\columnwidth]{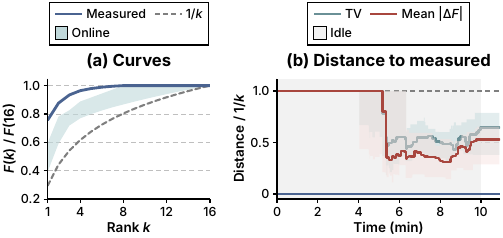}
  \caption{Online curve update from $1/k$ (Best-of-$N$, P1, 8 runs). (a) Normalized fidelity $F(k)/F(16)$ for the measured curve, $1/k$, and final online curves. (b) Distance to the measured curve over time (TV and mean $|\Delta F|$ at ranks 1, 2, 4, 8, relative to $1/k$; median and range). All updates occur during idle periods.}
  \label{fig:online}
\end{figure}